\documentclass[11pt]{article}
\usepackage[margin=0.82in]{geometry}
\usepackage{amsmath,amssymb,booktabs,graphicx,microtype,placeins,tabularx}
\usepackage[font=small,labelfont=bf]{caption}
\usepackage{xcolor}
\usepackage{tikz}
\usetikzlibrary{arrows.meta, positioning}
\usepackage[colorlinks=true,allcolors=blue!55!black,urlcolor=black]{hyperref}
\newcommand{\heldLUWindows}{191}

\newcommand{\heldLURecords}{20}

\newcommand{\heldPTWindows}{190}

\newcommand{\heldPTRecords}{20}

\newcommand{\heldSelectedMatchedHundredms}{165}

\newcommand{\heldPpeakGF}{4.0}

\newcommand{\heldPpeakIR}{2.0}

\newcommand{\heldQRSspanGF}{97.4}

\newcommand{\heldQRSspanIR}{16.3}

\newcommand{\heldTwidthIRSigned}{125.6}

\newcommand{\heldrefAVN}{10}

\newcommand{\heldptAVN}{20}

\newcommand{\heldrefQRSN}{11}

\newcommand{\heldptQRSN}{20}

\newcommand{\IRaccepted}{488}

\newcommand{\QTscore}{0.841}

\usepackage[square,numbers,sort&compress]{natbib}
\newcommand{\doi}[1]{doi: \begingroup\urlstyle{rm}\href{https://doi.org/#1}{\nolinkurl{#1}}\endgroup}
\graphicspath{{../figures/}{figures/}}

\hypersetup{
  pdftitle={MorphECG: Mathematical modeling and regional quantification of ECG morphology},
  pdfauthor={Gopika Praveen, Ajay Kumar, David J. Albers, and Deepak K. Agrawal}
}

\renewcommand{\topfraction}{.95}
\renewcommand{\textfraction}{.05}
\renewcommand{\floatpagefraction}{.7}

\title{MorphECG: Mathematical modeling and regional quantification of ECG morphology}

\author{
  Gopika Praveen$^{1}$, Ajay Kumar$^{1}$,
  David J. Albers$^{2,3,4}$, Deepak K. Agrawal$^{1,2,*}$\\[4pt]
  \small $^{1}$Department of Biosciences and Bioengineering,
  Indian Institute of Technology Bombay,\\
  \small Mumbai 400076, India\\[2pt]
  \small $^{2}$Department of Bioengineering,
  University of Colorado Denver \- Anschutz Medical Campus,\\
  \small Aurora, CO 80045, USA\\[2pt]
  \small $^{3}$Department of Biomedical Informatics,
  Columbia University, New York, NY 10027, USA\\[2pt]
  \small $^{4}$Department of Biomedical Informatics,
  University of Colorado Anschutz Medical Campus,\\
  \small Aurora, CO 80045, USA\\[4pt]
  \small $^{*}$Correspondence:
  \href{mailto:dkagrawal@iitb.ac.in}{dkagrawal@iitb.ac.in}
}

\date{}

\makeatletter
\let\savedmaketitle\maketitle
\let\savedatmaketitle\@maketitle
\let\savedtitle\title
\let\savedauthor\author
\let\saveddate\date
\let\savedthanks\thanks
\let\savedand\and
\makeatother
\begin{document}
\maketitle

%=============================================================

\begin{abstract}

\textbf{Background:}
Conventional electrocardiogram (ECG) measurements describe
individual waveform features but provide limited information
about changes involving several waves. We develop MorphECG
to represent the ECG mathematically and quantify morphological
deviations in different regions relative to a sinus-rhythm
reference.
\\
\textbf{Methods:}
MorphECG represents the P, Q, R, S, and T waves using 16
parameters. We compare global fitting (GF), local--global
fitting (LGF), and iterative refinement (IR) to examine how
local waveform information and fitting constraints affect
individual wave estimates. Nine model-derived descriptors
of timing, width, and relative amplitude are combined to
calculate atrioventricular (AV), QRS, and T morphology scores.
We analyze 507 ECG windows from LUDB, PTB, CPSC2018, MIT--BIH,
and ECG-RDVQ and independently evaluate the method using
381 additional windows from LUDB and PTB-XL.
\\
\textbf{Results:}
Although IR has a higher reconstruction error than GF,
it reduces the median discrepancies with independent LUDB
annotations for the P peak from \heldPpeakGF{} to
\heldPpeakIR{} ms and QRS span from \heldQRSspanGF{} to
\heldQRSspanIR{} ms. AV scores are higher in first-degree AV
block, while QRS and T scores increase in ventricular premature
beats across all seven paired MIT--BIH recordings.
The T score is more strongly associated with measured QT
than the R--T peak gap alone
(Spearman $\rho=\QTscore{}$ versus 0.656).
However, nominal T width differs from annotated duration,
and higher QRS scores in PTB-XL recordings reported as
normal indicate sensitivity to reference calibration.
\\
\textbf{Conclusions:}
MorphECG provides a component-based representation of ECG
morphology and quantifies regional changes beyond individual
ECG intervals. Further refinement and validation of component
estimation and reference calibration are needed to establish
its broader applicability.

\end{abstract}


%=============================================================

\section{Introduction}

The electrocardiogram (ECG) is widely studied, yet new
ways of analyzing its features continue to reveal clinically
useful information. For example, sample entropy of ECG-derived
heart rate time series was shown to decrease before clinical
signs of neonatal sepsis \citep{lake2002sampleentropy}.
A subsequent randomized trial reported lower mortality in
very-low-birth-weight infants when a heart rate characteristics
index incorporating sample entropy was displayed
\citep{moorman2011mortality}. These studies illustrate how
analysis of routinely recorded ECG signals can yield
information beyond conventional measurements.

Whereas heart rate variability describes changes between
successive beats, the morphology of individual beats provides
information about cardiac electrical activity. The P wave,
QRS complex, and T wave reflect atrial depolarization,
ventricular depolarization, and ventricular repolarization,
respectively. Clinical measurements such as the PR interval,
QRS duration, and QT interval describe their timing or
duration \citep{kligfield2007standardization,rautaharju2009qt}.
However, ECGs with similar QRS durations may differ in the
relative amplitudes of the Q, R, and S waves, just as ECGs
with similar QT intervals may differ in T-wave shape.
Indeed, combining T-wave descriptors can provide information
about repolarization morphology beyond QT measurements
\citep{graff2009quantitative}. This suggests that combining
descriptors within different ECG regions may help identify
where morphological changes occur and how extensive they are.

ECG features can be measured by identifying wave peaks,
onsets, and offsets, for example using wavelet-based
delineation methods
\citep{martinez2004wavelet,almeida2009multilead}.
Alternatively, the ECG can be represented as a combination
of mathematical functions whose parameters describe
individual waves. Gaussian and Gaussian-mesa functions
have been used for this purpose, and dynamical models
have been developed for waveform generation and estimation
\citep{suppappola1997gaussian,dubois2007mesa,mcsharry2003ecg,
sayadi2010bayesian,roonizi2013morphological}.
Model-derived parameters have also been used to quantify
morphological changes associated with drug administration
\citep{peng2019predictive}. More recently, frequency-modulated
M\"obius (FMM) models have been used to decompose ECGs
into individual waves and derive interpretable morphological
markers
\citep{rueda2021hidden,rueda2022markers,santamonica2026fmm,
rueda2026width}.

When model parameters are used to characterize ECG morphology,
their estimation becomes as important as the reconstruction
of the waveform itself. Since
different combinations of overlapping components can
produce similar reconstructed waveforms, minimizing the
overall reconstruction error does not necessarily yield
accurate estimates of each wave. Previous studies have
addressed this problem through parameter constraints and
specialized estimation procedures
\citep{awal2021optimization,rueda2021hidden}.
We therefore examine how different fitting approaches
affect individual wave estimates.

\begin{figure}[!ht]
\centering
\includegraphics[width=\linewidth]{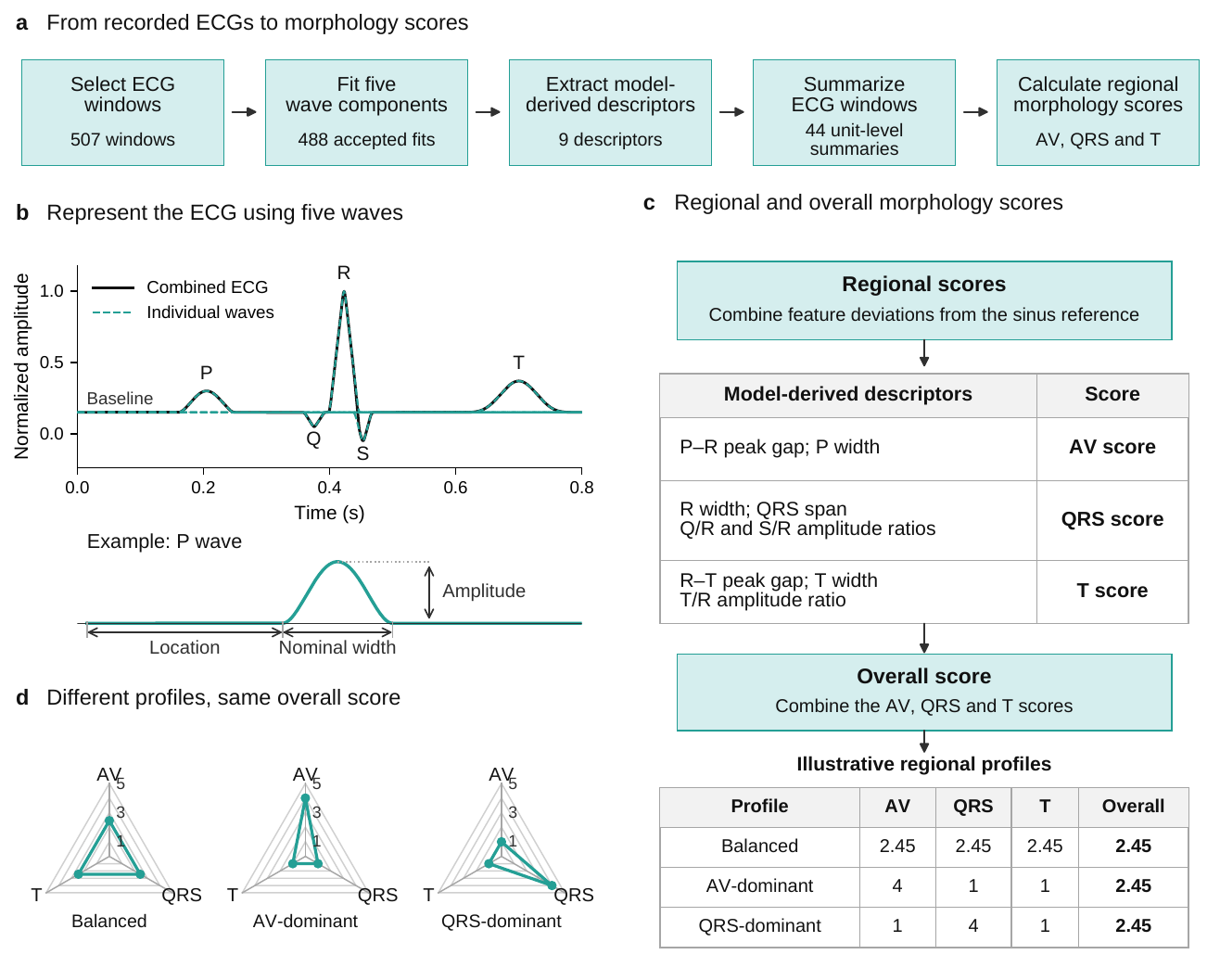}
\caption{\textbf{MorphECG framework for ECG representation and
regional morphology quantification.}
(a) Workflow from ECG window selection to regional morphology
scoring. (b) Mathematical representation of the ECG using five
waveform components and 16 parameters. (c) Model-derived
descriptors and their combination into AV, QRS, T, and overall
morphology scores. (d) Illustrative balanced, AV-dominant,
and QRS-dominant morphology profiles with identical overall
scores, demonstrating how regional scores distinguish
different patterns of morphological deviation.}
\label{fig:concept}
\end{figure}

In our earlier work on ventilator waveforms, we developed
mathematical models whose components describe specific
features of individual breaths and whose parameters quantify
waveform abnormalities
\citep{agrawal2021damaged,agrawal2024flow}.
Following a similar approach, we develop MorphECG to
represent and characterize ECG morphology
(Fig.~\ref{fig:concept}a). The model uses 16 parameters
to describe the locations, amplitudes, and widths of the
P, Q, R, S, and T waves and the baseline
(Fig.~\ref{fig:concept}b). We compare three fitting approaches
that differ in their use of local waveform information.
Since changes in morphology can involve several features,
we combine deviations in nine model-derived descriptors
from a sinus-rhythm reference to calculate regional
morphology scores for the atrioventricular (AV), QRS, and
T regions (Fig.~\ref{fig:concept}c). ECGs with similar
overall scores can thus have different regional profiles
(Fig.~\ref{fig:concept}d).

Using recordings from six public ECG datasets, we examine
how the fitting approach affects component estimates, how
individual descriptors contribute to regional scores,
and how these scores relate to selected ECG conditions
and established ECG measurements. We compare normal and
ventricular premature beats within the same recordings to
reduce inter-recording variability. Independent LUDB and
PTB-XL recordings are used to evaluate component estimation
and the applicability of the reference calibration,
respectively. Our aim is to characterize morphological
deviations, not to diagnose disease or grade its severity.

%=============================================================

\section{Methods}

\subsection{Defining waveform features and constructing the MorphECG model}

We represent the ECG as the sum of five temporally ordered
mathematical components corresponding to P, Q, R, S, and T
(Fig.~\ref{fig:concept}b). Each is described by a location
($\theta_j$), signed amplitude ($A_j$), and nominal width
($W_j$). A common baseline ($B$) accounts for the signal
offset, giving a total of 16 parameters. Denoting each
component by $f_j$, we write the estimated waveform and
parameter vector as

\begin{equation}
\hat{y}(\tau) = B + \sum_{j\,\in\,\{P,Q,R,S,T\}} f_j(\tau),
\qquad
\boldsymbol{p} = (\theta_P, A_P, W_P, \ldots,
\theta_T, A_T, W_T, B).
\label{eq:ecg-sum}
\end{equation}

\begin{figure}[!ht]
\centering
\includegraphics[width=\linewidth]{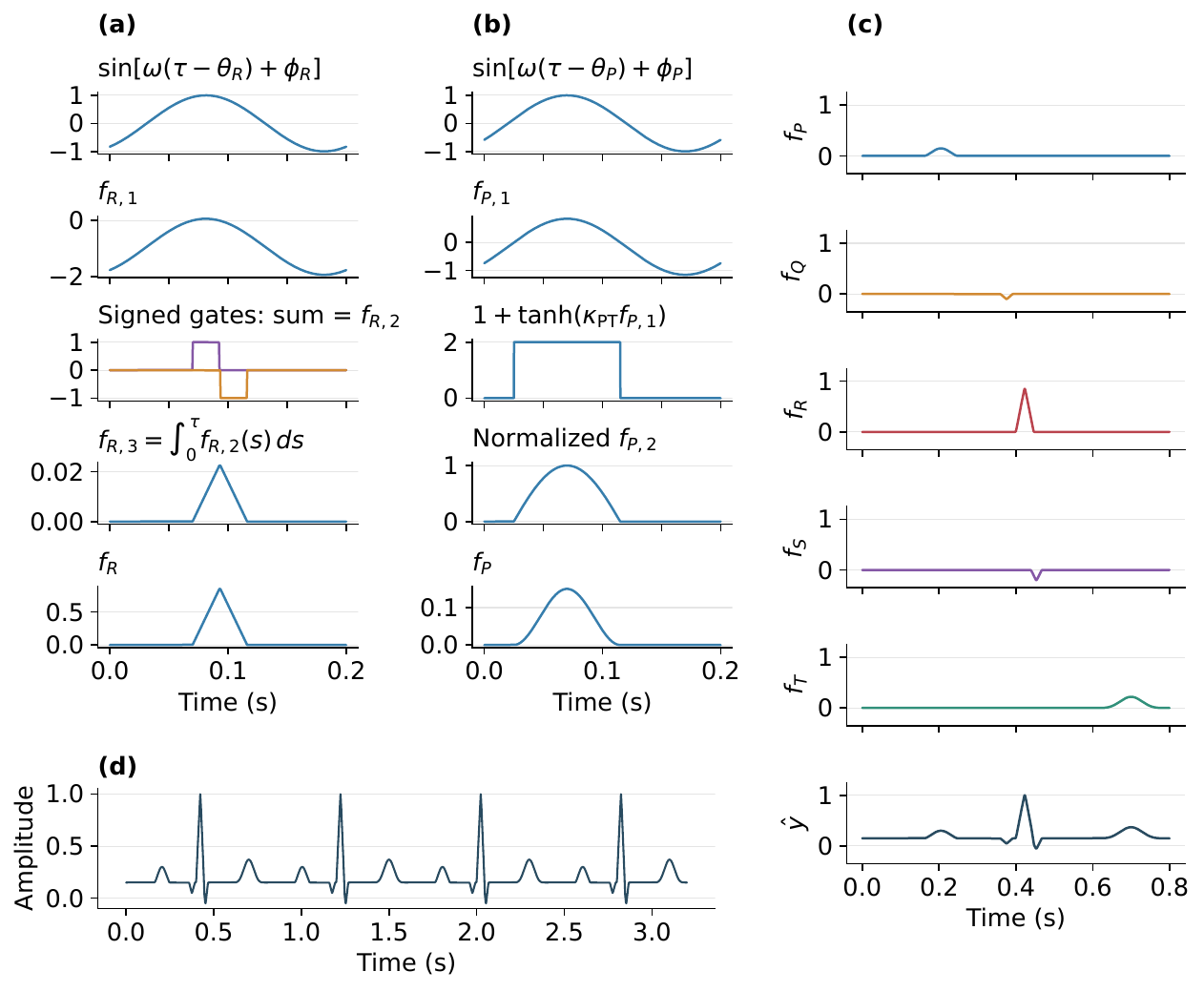}
\caption{\textbf{Mathematical construction of the MorphECG model.}
(a) Construction of the QRS components using shifted gating functions 
and integration. (b) Construction of the P and T components using 
nonlinear transformation and normalization. (c) Individual waveform 
components and their superposition to represent the ECG. 
(d) Periodic representation of the ECG waveform.}
\label{fig:model}
\end{figure}

Here, $\tau$ is time within the ECG window, $T_b$ is its
sampled duration, and $\omega=2\pi/T_b$. All components
are constructed from a sinusoidal signal, using different
transformations to obtain the sharper QRS deflections and
the rounded P and T waves (Fig.~\ref{fig:model}).
We denote the intermediate functions by $f_{j,1}$,
$f_{j,2}$, and, where needed, $f_{j,3}$.

\paragraph{Q, R, and S components:}
To reproduce the sharp QRS deflections, we construct two
gating functions from the same sinusoidal signal, one
delayed relative to the other (Fig.~\ref{fig:model}a).
Their difference, $f_{j,2}$, has positive and negative
portions that produce the rising and falling parts of the
component upon integration. We then normalize the integrated
signal $f_{j,3}$ and scale it by its amplitude parameter.
For $j\in\{Q,R,S\}$,

\begin{align}
  \beta_j &=
  \sin\!\left[\frac{\pi}{T_b}
  \left(\frac{T_b}{2}-\frac{W_j}{2}\right)\right],
  \quad \phi_j = \arcsin(\beta_j),
  \nonumber\\
  f_{j,1}(\tau) &=
  \sin[\omega(\tau-\theta_j)+\phi_j]-\beta_j,
  \label{eq:v}\\
  f_{j,2}(\tau) &=
  \tfrac{1}{2}\Bigl\{
  \tanh\bigl[\kappa_{\mathrm{QRS}}f_{j,1}(\tau)\bigr]
  -
  \tanh\bigl[
  \kappa_{\mathrm{QRS}}
  f_{j,1}(\tau-W_j/2-\delta)
  \bigr]\Bigr\},
  \label{eq:h}\\
  f_{j,3}(\tau) &= \int_0^\tau f_{j,2}(s)\,ds,
  \label{eq:H}\\
  f_j(\tau) &=
  A_j\frac{f_{j,3}(\tau)}
  {\max_{s\in[0,T_b]}f_{j,3}(s)}.
  \label{eq:gated}
\end{align}

The steepness parameter $\kappa_{\mathrm{QRS}}=10^3$
produces sharp transitions. The width parameter $W_j$
controls both the gate width and their relative delay,
while the additional delay $\delta=1$ ms separates the
positive and negative portions when both lie within the
window. Details of the numerical integration are given in
SI Note~\ref*{SI-sec:si-model}.

\paragraph{P and T components:}
For the rounded P and T waves, we construct a shifted
sinusoidal signal whose positive portion is determined by
the width parameter. The resulting signal $f_{j,2}$ is
normalized, raised to a fixed power, and scaled by the
amplitude parameter (Fig.~\ref{fig:model}b).
For $j\in\{P,T\}$,

\begin{align}
  \beta_j &=
  \sin\!\left[\frac{\pi}{T_b}
  \left(\frac{T_b}{2}-W_j\right)\right],
  \quad \phi_j = \arcsin(\beta_j),
  \nonumber\\
  f_{j,1}(\tau) &=
  \sin[\omega(\tau-\theta_j)+\phi_j]-\beta_j,
  \label{eq:u}\\
  f_{j,2}(\tau) &=
  f_{j,1}(\tau)\bigl[1+
  \tanh\!\bigl(\kappa_{\mathrm{PT}}f_{j,1}(\tau)\bigr)\bigr],
  \label{eq:g}\\
  f_j(\tau) &=
  A_j\left[
  \frac{f_{j,2}(\tau)-f_{j,2}^{\min}}
  {f_{j,2}^{\max}-f_{j,2}^{\min}}
  \right]^{\!\alpha_j},
  \qquad \alpha_P=2,\quad \alpha_T=6.
  \label{eq:rounded}
\end{align}

\begin{figure}[!ht]
\centering
\includegraphics[width=\linewidth]{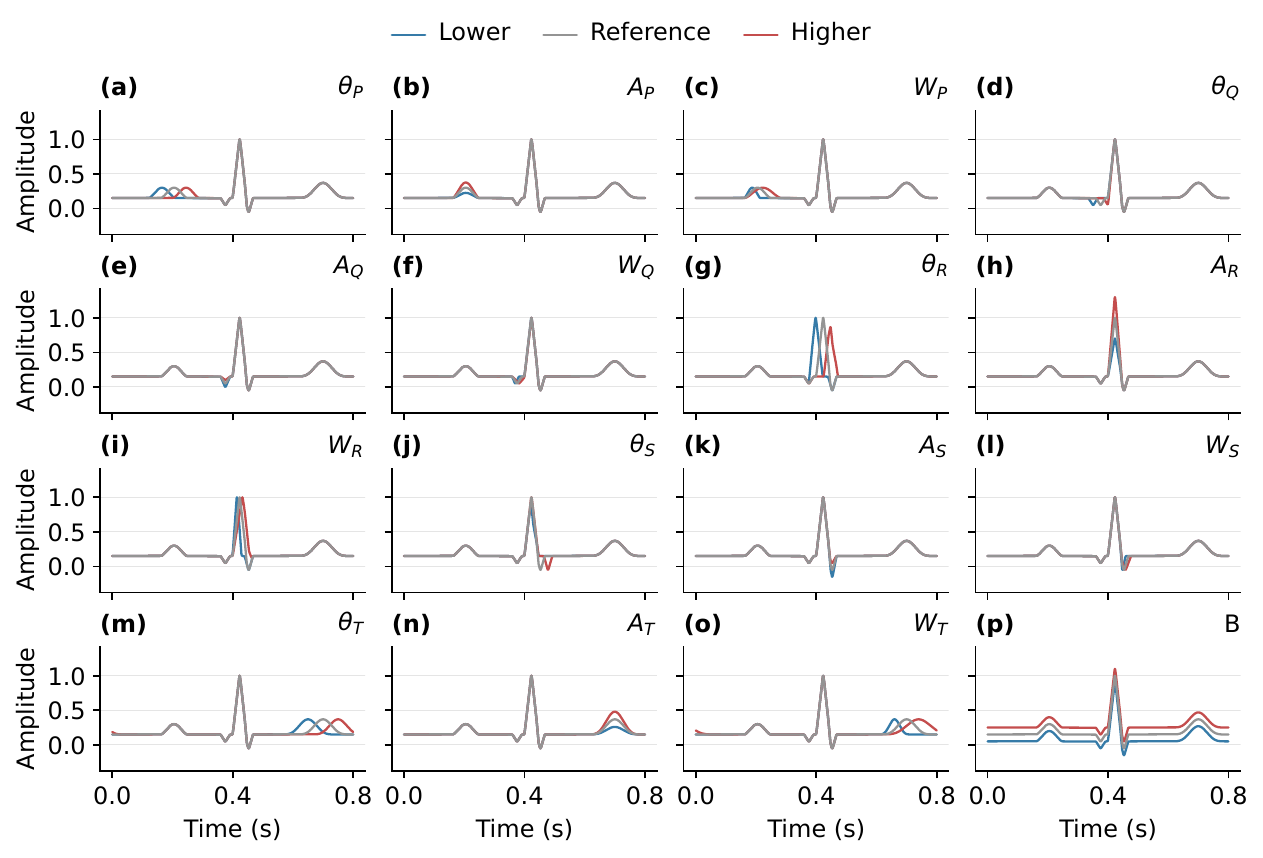}
\caption{\textbf{Effects of individual MorphECG model parameters on 
waveform morphology.} (a--o) Changes in component location, amplitude 
and width illustrate their effects on individual ECG waves. 
(p) Effect of the baseline parameter on the overall ECG waveform. Changing width can shift the component peak; periodic components extending beyond the window may reappear at its beginning. The base parameter bounds are given in Table~\ref{tab:param-map}.}
\label{fig:parameter-effects}
\end{figure}

With $\kappa_{\mathrm{PT}}=10^5$, the negative portion
of $f_{j,1}$ is suppressed. Increasing $\alpha_j$
concentrates the waveform around its peak without changing
its nominal width. The quantities $f_{j,2}^{\min}$ and
$f_{j,2}^{\max}$ are the sampled minimum and maximum,
respectively. Normalization allows the amplitude to be
controlled independently, with negative $A_j$ producing an
inverted wave. We fix the steepness parameters ($\kappa_{\mathrm{QRS}}$ and
$\kappa_{\mathrm{PT}}$), powers ($\alpha_P$ and $\alpha_T$),
and delay ($\delta$) to obtain the desired component shapes
without introducing additional parameters for estimation.
The nominal P and T timing conventions are given in
SI Note~\ref*{SI-sec:si-model}. The sum of the five
components gives a periodic ECG representation
(Fig.~\ref{fig:model}c,d). Figure~\ref{fig:parameter-effects}
illustrates the effects of individual parameters on ECG morphology.

\subsection{ECG data selection and preprocessing}

We use five public ECG datasets for the primary analysis
\citep{kalyakulina2020ludb,ludb2021data,bousseljot1995ptb,
alday2020challenge,challenge2022data,moody2001mitbih,mitbih2005data,
johannesen2014drug,pollard2026physionet}.
The cohorts are selected to examine different aspects of
ECG morphology (Table~\ref{tab:datasets}). Ref is used to
characterize typical ECG morphology and its variability,
whereas AVB is used to examine changes associated with
delayed atrioventricular conduction. As MIT N and MIT V come from the same recordings,
they allow us to examine changes in QRS morphology
associated with altered ventricular activation and
the accompanying changes in T-wave morphology,
while reducing the influence of intersubject variability. RDVQ comprises active postdose
recordings from 12 participants with measured QT intervals,
allowing us to examine the relationship between T-wave
morphology and ventricular repolarization timing.

\begin{table}[!h]
\centering
\small
\caption{ECG datasets used for the primary analysis and
independent evaluation. The seven MIT--BIH recordings shared
by MIT N and MIT V are counted only once in the primary total.}
\label{tab:datasets}
\setlength{\tabcolsep}{6pt}
\renewcommand{\arraystretch}{1.15}
\begin{tabular}{@{}llrcr@{}}
\toprule
Dataset & Group / purpose & Records & Lead & Windows \\
\midrule
\multicolumn{5}{@{}l}{\textit{Primary analysis}} \\
LUDB & Ref: sinus rhythm & 4 & II & 39 \\
PTB & Ref: sinus rhythm & 7 & II & 70 \\
CPSC2018 & AVB: first-degree AV block & 8 & II & 79 \\
MIT--BIH & MIT N: normal beats & 7 & MLII & 70 \\
MIT--BIH & MIT V: ventricular premature beats
         & 7 & MLII & 70 \\
ECG-RDVQ & RDVQ: QT association & 21 & II & 179 \\
\midrule
Primary total & & 47 & & 507 \\
\midrule
\multicolumn{5}{@{}l}{\textit{Independent evaluation}} \\
LUDB & Component estimation
     & \heldLURecords & II & \heldLUWindows \\
PTB-XL & Reference calibration
       & \heldPTRecords & II & \heldPTWindows \\
\bottomrule
\end{tabular}
\end{table}

For independent evaluation, we randomly select recordings
from LUDB v1.0.1 \citep{ludb2021data} that were not used
during development or pilot studies. These recordings
include diverse rhythms and morphologies, and their expert
annotations are used to evaluate the estimated wave
components. To further examine whether the morphological
variability characterized using Ref is representative of
another normal ECG population, we randomly select recordings
from distinct patients in fold 10 of PTB-XL v1.0.3
\citep{wagner2020ptbxl,ptbxl2022data}. We restrict this
selection to recordings with human-validated normal sinus
rhythm.

For each recording and beat class, we retain up to ten
complete ECG windows in chronological order. Windows are
centered on annotated beats in MIT--BIH and automatically
detected beats in the other datasets. For the Challenge-format
PTB recordings, beat centers detected in lead I are used
for lead-II analysis. Each window is min--max normalized
to reduce differences in amplitude scale and smoothed using
a third-order Savitzky--Golay filter
\citep{savitzky1964smoothing}. As the preceding beat may
interfere with P-wave estimation, the pre-center portion
of the window is shortened when needed during subsequent
fitting, based on the preceding beat center. The retained
samples are not renormalized. Further details of data selection and preprocessing are
provided in SI Note~\ref*{SI-sec:si-model} and SI Table~\ref*{SI-tab:preprocessing}. Recording
eligibility and RDVQ drug exposures are summarized in SI
Tables~\ref*{SI-tab:eligibility} and
\ref*{SI-tab:exposure}, respectively.

\subsection{Estimation of MorphECG parameters}

To examine how fitting choices affect waveform reconstruction
and the estimation of individual wave components, we consider
three approaches: global fitting (GF), local--global fitting
(LGF), and iterative refinement (IR). All three approaches
use the same mathematical model but differ in how local
waveform information and parameter constraints are incorporated
into the fitting procedure (Fig.~\ref{fig:fit}a; SI
Fig.~\ref*{SI-fig:estimation-workflow}). In GF, all 16 parameters are estimated simultaneously by
minimizing the sum of squared errors (SSE) over the entire
initial ECG window. To reduce sensitivity to initialization,
we perform the optimization using 40 starting vectors and
retain the converged, feasible solution with the lowest SSE.
The base parameter bounds are given in
Table~\ref{tab:param-map}, which also summarizes their
relation to the morphological quantities introduced in the
subsequent subsection. Component locations are constrained
relative to the beat center $r_0$, with a minimum separation
of 4 ms between successive locations to preserve their
temporal ordering:

\begin{equation}
  \theta_Q-\theta_P \ge 0.004, \quad
  \theta_R-\theta_Q \ge 0.004, \quad
  \theta_S-\theta_R \ge 0.004, \quad
  \theta_T-\theta_S \ge 0.004\;\text{s.}
  \label{eq:spacing}
\end{equation}

\begin{table}[!h]
\centering
\small
\caption{MorphECG parameters, base fitting ranges, and their
relation to the model-derived descriptors and regional
morphology scores defined in the subsequent subsection.
%Here, $r_0$ and $T_b$ denote the relative beat center and window duration, respectively, and $t_j$ denotes the time at which $|f_j(\tau)|$ is maximal over the sampled time points.
}
\label{tab:param-map}
\setlength{\tabcolsep}{3pt}
\renewcommand{\arraystretch}{1.18}
\begin{tabularx}{\linewidth}
{@{}l l l l >{\raggedright\arraybackslash}X@{}}
\toprule
Wave &
\shortstack[l]{Location $\theta_j$ (s)\\
\footnotesize Time shift} &
\shortstack[l]{Amplitude $A_j$\\
\footnotesize Height, polarity} &
\shortstack[l]{Width $W_j$ (s)\\
\footnotesize Temporal extent} &
Model-derived descriptors $\to$ regional score \\
\midrule

P &
$[L_P,r_0-0.12]$ &
$[-0.60,0.80]$ &
$[0.025,0.220]$ &
$t_R-t_P,\,W_P\to S_{\mathrm{AV}}$ \\

Q &
$[r_0-0.13,r_0-0.025]$ &
$[-0.80,0.35]$ &
$[0.008,0.080]$ &
$W_{\mathrm{QRS}},\,A_Q/A_R\to S_{\mathrm{QRS}}$ \\

R &
$[r_0-0.055,r_0+0.055]$ &
$[0.20,1.60]$ &
$[0.012,0.140]$ &
$W_R,\,W_{\mathrm{QRS}},\,A_Q/A_R,\,
A_S/A_R\to S_{\mathrm{QRS}}$;\newline
$t_R-t_P\to S_{\mathrm{AV}}$;\newline
$t_T-t_R,\,A_T/A_R\to S_{\mathrm{T}}$ \\

S &
$[r_0+0.020,r_0+0.16]$ &
$[-0.90,0.35]$ &
$[0.008,0.100]$ &
$W_{\mathrm{QRS}},\,A_S/A_R\to S_{\mathrm{QRS}}$ \\

T &
$[r_0+0.13,U_T]$ &
$[-0.70,0.90]$ &
$[0.050,0.380]$ &
$t_T-t_R,\,W_T,\,A_T/A_R\to S_{\mathrm{T}}$ \\

\midrule
Baseline &
\multicolumn{3}{@{}l@{}}
{$B\in[-0.35,0.55]$ (shifts the entire waveform)} &
No direct descriptor \\
\bottomrule
\end{tabularx}
\end{table}

As the P wave generally has a small amplitude relative to
the QRS complex, errors in its estimation may contribute
relatively little to the overall SSE. Consequently, a good
waveform reconstruction does not necessarily imply that the
P component is well estimated. To address this, we introduce
LGF, in which local waveform information is used to estimate
the P and T components before fitting the entire waveform.
The P parameters ($\theta_P,A_P,W_P$) are estimated from
the region preceding ventricular activation, whereas the
T parameters ($\theta_T,A_T,W_T$) are estimated from the
region following it. We then fix the three P parameters
and optimize the remaining 13 parameters, using the local
T estimates for initialization. Moreover, we restrict the
QRS components to a region identified from rapid waveform
changes and constrain the T component to lie within the
selected window.

Although fixing the P parameters preserves the local
estimate, it prevents their subsequent adjustment in
relation to the other wave components. We therefore
introduce IR, in which all 16 parameters are refined
starting from the LGF estimates. The refinement is performed
in three successive stages. The first minimizes the overall
reconstruction error, whereas the subsequent two also
account for the local P-wave error and penalize deviations
from the locally estimated P width. The bounds on P width
and peak location are progressively tightened across these
stages. The objective function is given by

\begin{equation}
 J=\sum_i(y_i-\hat y_i)^2+\lambda E_P+
 \mu\left(\frac{W_P-W_{P,0}}{0.010\,\mathrm{s}}\right)^2,
 \label{eq:objective}
\end{equation}

where $E_P$ is the sum of squared residuals in the P region
after removing a linear trend, $W_{P,0}$ is the locally
estimated P width, and $\lambda$ and $\mu$ determine the
relative contributions of the local fitting error and width
penalty, respectively. The width penalty allows the P width
to vary while limiting deviations from its local estimate.
Each stage is initialized using the estimates from the
preceding stage and retains the component placement and
ordering constraints. We use sequential
least-squares quadratic programming (SLSQP) for parameter
optimization. Neither clinical intervals nor regional
morphology scores are used in the objective function.

%For LGF and IR, the pre-center portion of the ECG window is shortened when needed, as described in the preceding subsection, to reduce interference from the preceding beat. GF uses the entire initial window. 

For each approach, we retain converged fits that satisfy
the parameter constraints and have an RMSE $\leq 0.08$
and a Pearson correlation coefficient $\geq 0.90$ over
the fitted ECG window. However, since these criteria
assess the overall reconstruction rather than individual
wave components, we additionally assess the reliability
of the local P estimate before using it to characterize
atrial morphology and atrioventricular timing. The local
estimate must explain sufficient waveform variation and
provide consistent estimates of P-wave peak location and
width across local searches. Fits that fail this additional
screen remain eligible for QRS and T morphology analysis.
MIT V windows are excluded from the analysis of
atrioventricular timing because the preceding P wave may
not be associated with the selected QRS complex. The same fitting and acceptance criteria are applied to
the independent cohorts. Further details of parameter
estimation and acceptance criteria are provided in SI
Note~\ref*{SI-sec:si-fitting} and SI
Tables~\ref*{SI-tab:fitting-settings}, \ref*{SI-tab:stages}, and
\ref*{SI-tab:p-screen}.

\subsection{Quantifying morphological changes using model parameters}

From the 16 parameters estimated using IR, we derive nine
descriptors that characterize the timing, width, and relative
amplitude of the fitted wave components
(Table~\ref{tab:param-map}). Based on their physiological
relevance, we group these descriptors into the AV, QRS,
and T regions. For the AV region, we use the nominal P width ($W_P$)
and P--R peak gap ($t_R-t_P$) to characterize atrial
activation and its timing relative to ventricular activation.
For the QRS region, we use the nominal R width ($W_R$),
QRS span ($W_{\mathrm{QRS}}$), and signed amplitude ratios
($A_Q/A_R$ and $A_S/A_R$) to characterize the temporal
extent and shape of the QRS complex. We define the QRS
span as
\[
 W_{\mathrm{QRS}} =
 \max_{j\in\{Q,R,S\}}(\theta_j+W_j+\delta)
 - \min_{j\in\{Q,R,S\}}(\theta_j),
\]
which accounts for the nominal support of the Q, R,
and S components, including the gate delay $\delta$.
For the T region, we use the R--T peak gap ($t_T-t_R$),
nominal T width ($W_T$), and signed amplitude ratio
($A_T/A_R$) to characterize T-wave morphology and its
timing relative to ventricular activation. The signed
amplitude ratios account for both relative magnitude
and polarity. Note that these descriptors characterize
the fitted wave components and are not equivalent to
clinically measured PR intervals, QRS durations, or
QT intervals.

To reduce the influence of beat-to-beat variability,
we calculate the median of each descriptor across at
least three eligible ECG windows per recording and,
for MIT--BIH, separately for each beat class. For RDVQ,
the descriptors are further aggregated at the participant
level. These median values are used to calculate the
regional morphology scores. As the descriptors differ in units and exhibit different
degrees of variability, we standardize them relative to
Ref before combining them. For reference values $x_i$
of a given descriptor, we calculate the median $m$ and
a robust measure of variability $s$:
\begin{equation}
 m=\operatorname{median}_i(x_i),\qquad
 s=\max\!\left(1.4826\operatorname{median}_i|x_i-m|,
 10^{-6}\right).
 \label{eq:reference}
\end{equation}
Timing and width descriptors are expressed in
seconds when calculating the standardized deviations. We use the median absolute deviation to reduce the
influence of extreme values on the estimated variability.
The factor 1.4826 makes this measure comparable to the
standard deviation under normality, whereas the positive
floor prevents division by zero (SI Note~\ref*{SI-sec:si-measurements}). The standardized
deviation of a descriptor value $x$ from Ref is then
given by
\[
 z=\operatorname{clip}\left[\frac{x-m}{s},-5,5\right].
\]
Clipping limits the influence of individual extreme
deviations on the regional scores. For the P--R and R--T peak gaps, R and T widths, and
QRS span, we focus on increases in temporal extent
relative to Ref and therefore use $d=\max(z,0)$.
For P width and the amplitude ratios, we consider
deviations in either direction using $d=|z|$.
We combine the descriptor deviations within each region
by calculating their root-mean-square:
\begin{equation}
 S_r=\sqrt{\frac{1}{n}\sum_{i=1}^n d_i^2},
 \qquad r\in\{\mathrm{AV},\mathrm{QRS},\mathrm{T}\},
 \label{eq:score}
\end{equation}
where $n$ is the number of descriptors in the region
(2 for AV, 4 for QRS, and 3 for T). As both R width
and QRS span are included, width-related changes are
represented by two of the four descriptors contributing
to the QRS score. When all three regional scores are
available, we combine them with equal weighting to
obtain an overall morphology score:
\begin{equation}
 S_{\mathrm{all}}=
 \sqrt{\frac{S_{\mathrm{AV}}^2+
 S_{\mathrm{QRS}}^2+S_{\mathrm{T}}^2}{3}}.
 \label{eq:phenotype}
\end{equation}

All scores range from 0 to 5 and quantify morphological
deviations from Ref rather than disease severity.
Whereas the overall score summarizes the extent of
morphological deviation, the regional scores indicate
how these deviations are distributed across the ECG.
Thus, ECGs with identical overall scores may exhibit
different regional patterns of morphological change.

\subsection{Evaluating model-derived morphology scores}

\noindent\textit{Identification of regional morphological changes:}
We compare AV, QRS, and T scores across the five ECG
groups to examine whether morphological changes occur
in the expected regions. We also examine the contributions
of individual descriptors to understand which waveform
changes account for differences in the AV and QRS scores.
Since MIT N and MIT V come from the same recordings,
we additionally compare their QRS and T scores within
each recording, thereby reducing the influence of
inter-recording variability.

\noindent\textit{Advantage of combining descriptors:}
As ventricular premature beats generally exhibit broader
QRS complexes, individual width measures may be sufficient
to distinguish them from normal beats. We therefore compare
the QRS score with R width, QRS span, and direct energy
width, which measures the temporal spread of rapid
waveform changes around the beat center
(SI Note~\ref*{SI-sec:si-measurements}). For each measure,
we calculate the area under the receiver operating
characteristic curve (AUROC) for distinguishing accepted
MIT N and MIT V beats within each recording and average
it across the seven recordings. Beat-level scores use
the recording-level reference calibration.

\noindent\textit{Relationship with measured QT:}
Since the T descriptors characterize the timing, width,
and relative amplitude of the T component, we examine
how these descriptors, individually and in combination,
relate to measured QT. Using the RDVQ recordings, we
calculate Spearman's rank correlations of the T descriptors
and T score with QT and Fridericia-corrected QT
($\mathrm{QTcF}=\mathrm{QT}/\mathrm{RR}^{1/3}$, with RR
in seconds). For participants with multiple recordings,
we take the medians of the recording-level descriptors
and scores to obtain one observation per participant.

\noindent\textit{Influence of reference selection:}
As the regional scores quantify deviations from Ref,
their values depend on the ECGs used to establish
the reference. {
We examine this dependence for all three regional scores
by excluding one eligible Ref recording at a time and by
using LUDB, PTB and PTB-XL separately as references,
while keeping the evaluation descriptors unchanged.
} We further examine whether the reference
calibration is transferable to another normal ECG
population by applying it to the independent PTB-XL
cohort without recalibration. Further details are provided in
SI Note~\ref*{SI-sec:si-measurements}.

\section{Results}

\subsection{Reproducing diverse ECG morphologies}

\begin{figure}[!h]
\centering
\includegraphics[width=\linewidth]{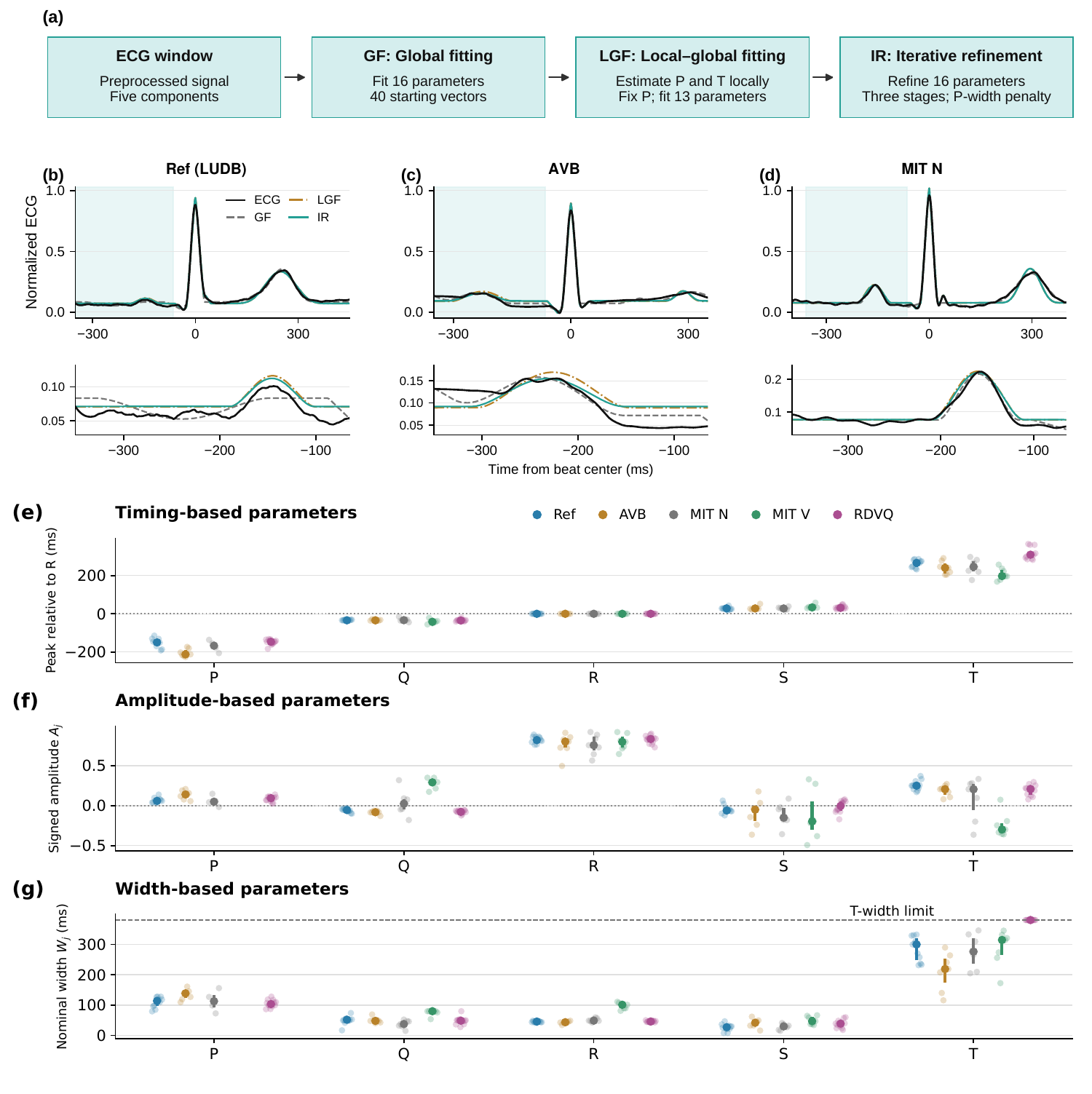}
\caption{\textbf{MorphECG fitting approaches and fitted parameters.}
(a) GF, LGF, and IR fitting schemes.
(b--d) Representative fits with enlarged pre-QRS regions for
Ref (LUDB), AVB, and MIT N, respectively.
(e--g) Relative peak locations, signed amplitudes, and nominal
widths obtained using IR. Faint points indicate individual
summaries; solid points and bars indicate medians and
interquartile ranges. The dashed line indicates the upper bound of $W_T$.}
\label{fig:fit}
\end{figure}

We first examine how the fitting approach affects waveform
reconstruction and component estimation (Fig.~\ref{fig:fit}a).
Representative fits from Ref, AVB, and MIT N show that
MorphECG reproduces variations in wave polarity, amplitude,
and width (Fig.~\ref{fig:fit}b--d). Although all three
approaches reproduce the dominant QRS complex, incorporating
local waveform information in LGF and IR improves the
estimation of the P component. GF, however, gives the
lowest reconstruction error across the primary windows
accepted by all three approaches
(SI Note~\ref*{SI-sec:atlas} and SI
Tables~\ref*{SI-tab:peaks} and
\ref*{SI-tab:refinement}).

In the independent LUDB recordings, IR reduces the median
discrepancies between estimated and annotated P peaks,
between nominal P width and annotated P duration, and
between QRS span and annotated QRS duration. Conversely,
the discrepancy between nominal T width and annotated
T duration increases relative to GF
(SI Note~\ref*{SI-sec:si-measurements} and
SI Table~\ref*{SI-tab:external-annotations}). As our objective is to characterize individual wave components
rather than minimize reconstruction error alone, we use IR
for the subsequent analysis. Of the 507 primary ECG windows,
\IRaccepted{} satisfy the reconstruction criteria.
Additional fits from each primary dataset and beat class
are shown in SI Figs.~\ref*{SI-fig:ir-reconstruction}--
\ref*{SI-fig:atlas-rdvq}. IR also satisfies the reconstruction
criteria in 164 of 191 independent LUDB windows and
185 of 190 PTB-XL windows
(SI Table~\ref*{SI-tab:external-fits}).

We next examine whether the fitted parameters capture
expected morphological changes across the ECG groups
(Fig.~\ref{fig:fit}e--g). As expected, the P--R peak
gap is greater in AVB than in Ref, consistent with
delayed atrioventricular conduction. The R--T peak gap
is greater in RDVQ than in Ref
(Fig.~\ref{fig:fit}e). Whereas $A_R$ varies relatively
little across groups, $A_Q$ and $A_S$ show greater
variation. In MIT V, the positive fitted $A_Q$ captures
changes in QRS shape, whereas the negative $A_T$ captures
the predominantly inverted T-wave morphology
(Fig.~\ref{fig:fit}f). As expected, the fitted Q and R components are wider
in MIT V than in MIT N, consistent with altered
ventricular activation (Fig.~\ref{fig:fit}g).
The P component is also wider in AVB, although this
is not a defining feature of first-degree AV block.
In RDVQ, $W_T$ approaches its upper fitting bound in
nearly all windows, limiting its ability to characterize
T-wave variability (SI Note~\ref*{SI-sec:paired-results}).

\subsection{Characterizing ECG morphology using regional scores}

\begin{figure}[!ht]
\centering
\includegraphics[width=\linewidth]{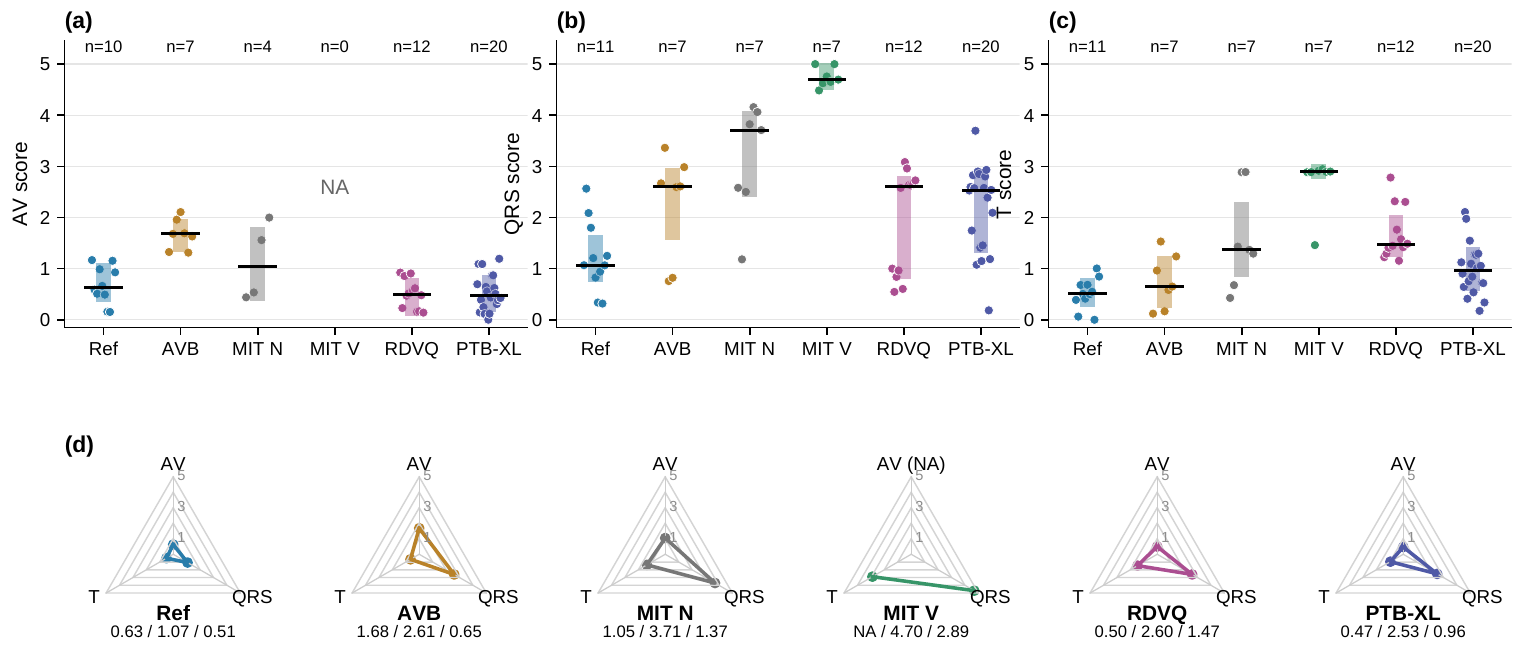}
\caption{\textbf{Regional morphology profiles across ECG groups.}
(a--c) AV, QRS, and T scores (median and interquartile range).
(d) Radar plots of median regional scores.
PTB-XL is the independent normal sinus-rhythm cohort scored
against Ref. All scores are obtained using IR.
$n$ denotes the number of eligible summaries; NA indicates
an unavailable score.}
\label{fig:scores}
\end{figure}

We next examine whether the regional scores capture
expected morphological changes across the ECG groups
(Fig.~\ref{fig:scores}). The nonzero scores in Ref
reflect variability among the reference ECGs
(SI Table~\ref*{SI-tab:calibration} and
SI Fig.~\ref*{SI-fig:descriptors}). As expected, the
median AV score is higher in AVB than in Ref and MIT N,
with a greater deviation in the P--R peak gap than in
P width, consistent with delayed atrioventricular
conduction (Fig.~\ref{fig:scores}a;
SI Note~\ref*{SI-sec:regional-results}). The median QRS score is highest in MIT V, consistent
with altered ventricular activation (Fig.~\ref{fig:scores}b).
In MIT V, R width and QRS span account for approximately
43\% of the squared QRS score at the median, whereas amplitude
ratios account for a much larger share in the other groups.
The QRS score thus captures changes in both waveform
width and shape (SI Note~\ref*{SI-sec:regional-results}).
As expected from secondary repolarization changes,
the median T score is also higher in MIT V than in
MIT N (Fig.~\ref{fig:scores}c), with deviations in
$A_T/A_R$ reaching the clipping limit in six of the
seven MIT V recording summaries
(SI Note~\ref*{SI-sec:regional-results}). The combined regional profiles thus capture the expected
changes associated with delayed atrioventricular conduction
and altered ventricular activation and repolarization
(Fig.~\ref{fig:scores}d). Moreover, the elevated QRS
scores in AVB and RDVQ show that morphological deviations
are not necessarily restricted to the regions primarily
associated with these groups.

Since RDVQ includes measured QT intervals, we further
examine how model-derived T morphology relates to
ventricular repolarization timing. As expected, the
R--T peak gap is positively correlated with QT across
the 12 RDVQ participants. The T score exhibits a higher
rank correlation with QT ($\rho=0.841$ versus $0.656$),
suggesting that combining descriptors may capture
additional QT-related variability. However, both
correlations are weaker after heart-rate correction,
and excluding $W_T$ leaves the T-score correlations unchanged
(SI Fig.~\ref*{SI-fig:qt} and
SI Table~\ref*{SI-tab:qt}). When the independent PTB-XL cohort is scored using Ref,
the median AV score is similar, whereas the QRS and T
scores are higher (Fig.~\ref{fig:scores}a--c). The greater
variability in QRS amplitude ratios in PTB-XL
(SI Table~\ref*{SI-tab:external-descriptors}), together
with their substantial contributions to the QRS score
(SI Note~\ref*{SI-sec:regional-results}),
suggests that Ref does not fully capture the variability
in QRS morphology observed in PTB-XL.

{
The sensitivity analysis shows that MIT V retains the
highest median QRS score under all four reference
calibrations. The median AV score in AVB exceeds that
in MIT N in eight of ten leave-one-reference-out
comparisons, but not when PTB alone is used as Ref.
The median T scores of MIT N and MIT V are similar
under LUDB-only calibration
(SI Tables~\ref*{SI-tab:reference-deletion} and
\ref*{SI-tab:reference-source}).
}

\subsection{Comparing normal and ventricular premature beats}

\begin{figure}[!ht]
\centering
\includegraphics[width=\linewidth]{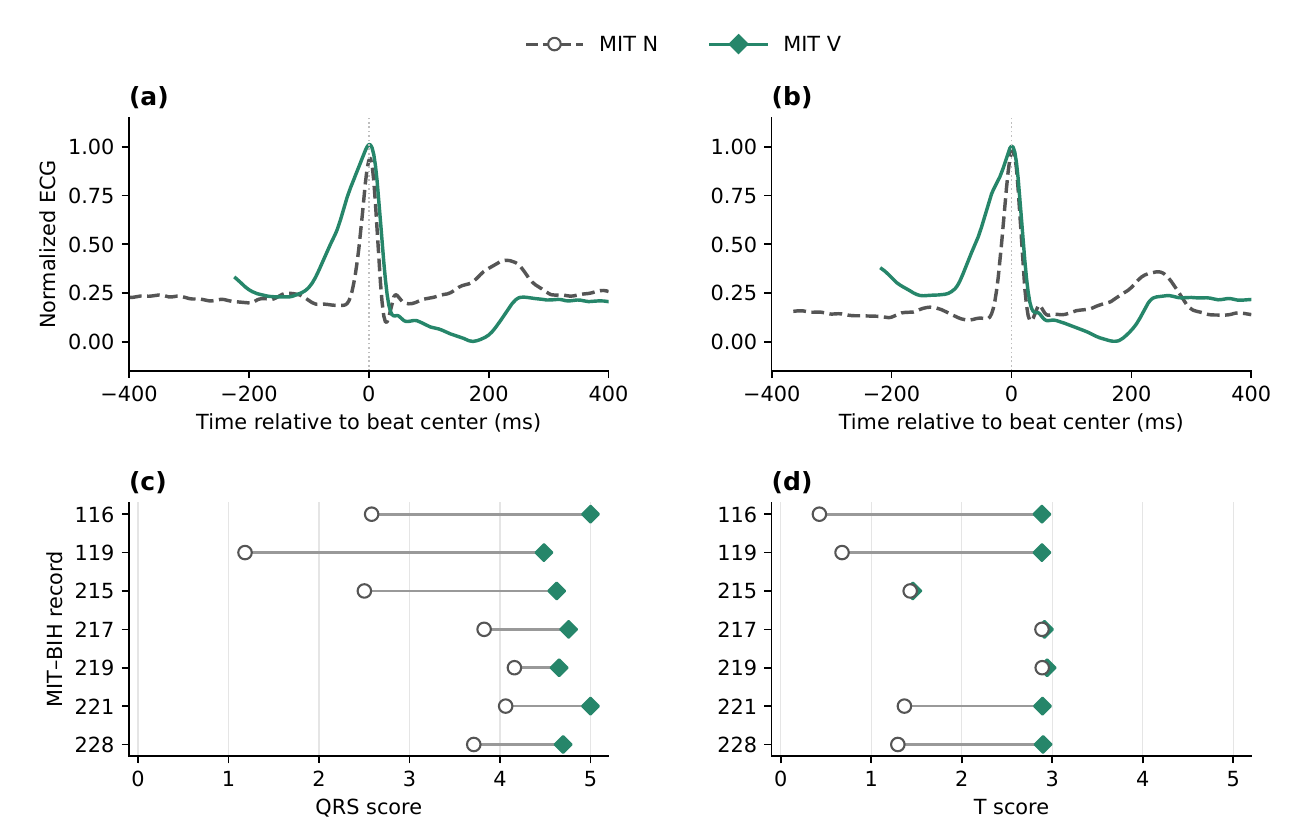}
\caption{\textbf{Morphological differences between normal
and ventricular premature beats.}
(a,b) Representative MIT N and MIT V waveforms from
MIT--BIH record 116.
(c,d) Paired QRS and T scores obtained using IR.
Each horizontal line connects scores from the same
recording.}
\label{fig:morphology}
\end{figure}

To reduce the influence of inter-recording variability,
we compare MIT N and MIT V within the same seven
MIT--BIH recordings. As expected, representative MIT V
beats exhibit broader QRS complexes and altered T-wave
polarity (Fig.~\ref{fig:morphology}a,b). These changes
are reflected in higher QRS and T scores in all seven
recordings, with median increases of 0.99 and 1.53,
respectively (Fig.~\ref{fig:morphology}c,d), although
the increase in T score is small in three recordings.
Both R width and QRS span increase in all seven
recordings (SI Fig.~\ref*{SI-fig:mit-width-auroc}a).

Since broader QRS complexes alone may distinguish
ventricular premature beats, we compare the QRS score
with R width, QRS span, and direct energy width.
All four measures provide similar within-recording
discrimination, with mean AUROCs ranging from 0.990
to 1.000 (SI Fig.~\ref*{SI-fig:mit-width-auroc}).
Thus, although combining descriptors does not improve
discrimination in this comparison, it characterizes
changes in both QRS width and shape.

\section{Discussion}

MorphECG represents the ECG in terms of individual waves, like
previous parametric models
\citep{suppappola1997gaussian,rueda2021hidden,rueda2022markers}.
Here, we further examine how the estimated wave components
can be used to quantify morphological changes in different
ECG regions. Our comparison of fitting approaches shows
that accurate waveform reconstruction does not necessarily
imply accurate estimation of individual wave components.
Although GF gives the lowest overall reconstruction error,
incorporating local waveform information and fitting
constraints in LGF and IR improves the estimation of the
P and QRS components. Thus, the choice of fitting approach
depends on whether the objective is to reproduce the waveform
or characterize its individual components.

As morphological changes may involve several waveform
characteristics, combining descriptors provides a means
of examining these changes within each ECG region.
The higher AV scores in AVB are primarily associated
with a greater P--R peak gap, consistent with delayed
atrioventricular conduction. In contrast, the higher QRS
and T scores in MIT V reflect changes in ventricular
depolarization and repolarization morphology. Although
the QRS score does not improve discrimination between
normal and ventricular premature beats over individual
width measures, it accounts for changes in both the
temporal extent and shape of the QRS complex. Moreover,
examining the contributions of individual descriptors
allows similar regional scores arising from different
morphological changes to be distinguished.

Previous studies have shown that T-wave morphology can
provide information beyond QT measurements
\citep{graff2009quantitative,johannesen2014drug}.
In RDVQ, the T score shows a higher correlation with
measured QT than the R--T peak gap alone, although the
association is weaker after heart-rate correction.
Given the limited number of participants, these results
do not establish the superiority of the combined score,
drug-specific effects, or the accuracy of QT estimation.

The interpretation of regional scores also depends on
the reference population. Although the independent PTB-XL
recordings are classified as normal, their QRS and T scores
are higher than those in Ref. As the QRS amplitude ratios
exhibit relatively little variability within Ref, even
small differences in these ratios can result in high
scores. A larger and more diverse reference population
is therefore needed to account for physiological variability
and differences in recording conditions. Furthermore,
the scores depend on the direction of deviation considered
for each descriptor. As only increases in selected timing
and width descriptors contribute to the scores, other
potentially relevant morphological changes may not be
captured.

Several limitations arise from the mathematical representation
and parameter estimation procedure. Different parameter
combinations can produce similar waveforms, and smoothing
can alter sharp QRS features (SI Note~\ref*{SI-sec:atlas}).
Although local waveform information and fitting constraints
improve component estimation, they do not establish the
uniqueness of the estimated parameters. Moreover, the
discrepancy between nominal T width and annotated duration,
together with the tendency of $W_T$ to reach its upper
fitting bound in RDVQ, indicates a need to refine the
mathematical representation of the T component. Further
validation of individual component estimates and assessment
of their reliability across diverse ECG morphologies are
also needed. The model-derived descriptors should therefore
be interpreted as characteristics of the fitted waveform
rather than clinical ECG measurements, whereas the regional
scores quantify selected morphological deviations from
the reference population rather than disease severity.

\section{Conclusions}

MorphECG provides a mathematical framework for characterizing
ECG morphology using parameters of individual wave components.
Our results show that accurate waveform reconstruction does
not necessarily ensure accurate component estimation and
that incorporating local waveform information and fitting
constraints can improve these estimates. Combining
model-derived descriptors of timing, width, and relative
amplitude allows morphological changes to be quantified
separately in the AV, QRS, and T regions. Further refinement
of component estimation and validation using larger and
more diverse ECG populations are needed before clinical
application.

\section*{Data and code availability}

This study used publicly available, de-identified ECG recordings. No new participants were recruited, and no new participant data were collected. The analysis code is available from the corresponding author upon reasonable request.

\section*{Funding}

This work was supported by an IIT Bombay Seed Grant (RD/0523-IRCCSH0-024), Institution of Eminence funding, and the IIT Bombay Institute Postdoctoral Fellows Program.

\section*{Author contributions}

Gopika Praveen, Ajay Kumar, and Deepak K. Agrawal contributed to conceptualization, methodology, software, data curation, formal analysis, validation, visualization, and supervision. Gopika Praveen and Deepak K. Agrawal wrote the manuscript. David J. Albers contributed to the interpretation of results and critical revision of the manuscript. All authors reviewed and approved the final manuscript.

\section*{Declaration of competing interests}

The authors declare no conflicts of interest, financial or otherwise.

\section*{Declaration of generative AI and AI-assisted technologies in manuscript preparation}
ChatGPT was used to assist with language editing, literature review, and citation validation. The authors are responsible for verifying the analysis and the final manuscript.

\begingroup
\small
\setlength{\bibsep}{2pt}

\endgroup

\clearpage
\setcounter{section}{0}
\setcounter{figure}{0}
\setcounter{table}{0}
\setcounter{equation}{0}
\renewcommand{\theHsection}{SI.\arabic{section}}
\renewcommand{\theHfigure}{SI.\arabic{figure}}
\renewcommand{\theHtable}{SI.\arabic{table}}
\renewcommand{\theHequation}{SI.\arabic{equation}}
\graphicspath{{figures/}}
\setlength{\parindent}{0pt}
\setlength{\parskip}{4pt}
\setlength{\textfloatsep}{9pt plus 2pt minus 2pt}
\setlength{\intextsep}{7pt plus 2pt minus 2pt}
\setlength{\floatsep}{8pt plus 2pt minus 2pt}
\setlength{\tabcolsep}{4pt}
\renewcommand{\arraystretch}{1.12}
\renewcommand{\thesection}{S\arabic{section}}
\renewcommand{\thetable}{S\arabic{table}}
\renewcommand{\thefigure}{S\arabic{figure}}
\renewcommand{\topfraction}{.95}
\renewcommand{\textfraction}{.05}
\renewcommand{\floatpagefraction}{.7}

\makeatletter
\setlength{\@fptop}{0pt}
\setlength{\@fpsep}{12pt}
\setlength{\@fpbot}{0pt plus 1fil}
\makeatother

\makeatletter
\let\maketitle\savedmaketitle
\let\@maketitle\savedatmaketitle
\let\title\savedtitle
\let\author\savedauthor
\let\date\saveddate
\let\thanks\savedthanks
\let\and\savedand
\makeatother
\title{Supplementary Information\\[4pt]
\large MorphECG: Mathematical modeling and regional quantification of ECG morphology}

\author{
  Gopika Praveen$^{1}$, Ajay Kumar$^{1}$,
  David J. Albers$^{2,3,4}$, Deepak K. Agrawal$^{1,2,*}$\\[4pt]
  \small $^{1}$Department of Biosciences and Bioengineering,
  Indian Institute of Technology Bombay,\\
  \small Mumbai 400076, India\\[2pt]
  \small $^{2}$Department of Bioengineering,
  University of Colorado Denver \- Anschutz Medical Campus,\\
  \small Aurora, CO 80045, USA\\[2pt]
  \small $^{3}$Department of Biomedical Informatics,
  Columbia University, New York, NY 10027, USA\\[2pt]
  \small $^{4}$Department of Biomedical Informatics,
  University of Colorado Anschutz Medical Campus,\\
  \small Aurora, CO 80045, USA\\[4pt]
  \small $^{*}$Correspondence:
  \href{mailto:dkagrawal@iitb.ac.in}{dkagrawal@iitb.ac.in}
}

\date{}

\raggedbottom
\maketitle
\clearpage

\section{Model settings and ECG data}
\label{SI-sec:si-model}\label{SI-sec:si-cohort}

For the QRS components, we integrate the shifted
periodic gates using the trapezoidal rule with a
step size of at most $25~\mu$s. For a complete P
or T component, the nominal onset, end and peak
locations are $\theta_j$, $\theta_j+W_j$ and
$\theta_j+W_j/2$, respectively.

The Ref recordings are selected from
LUDB~\cite{SI-Kalyakulina2020} and
PTB~\cite{SI-Bousseljot1995}, whereas the AVB recordings
are selected from CPSC2018~\cite{SI-Liu2018}.
The selected recordings and their eligibility criteria
are given in Table~\ref{SI-tab:eligibility}.
PTB and CPSC2018 use the 12-lead Challenge format
and diagnostic codes~\cite{SI-PerezAlday2020}.

\begin{table}[!h]
\centering
\small
\caption{\textbf{Recordings selected for Ref and AVB.}
Recordings are selected using diagnostic labels rather
than the morphology of individual beats.}
\label{SI-tab:eligibility}
\begin{tabular}{@{}p{0.15\linewidth}
                  p{0.40\linewidth}
                  p{0.39\linewidth}@{}}
\toprule
Dataset & Record identifiers & Selection criterion \\
\midrule
LUDB & 187, 193, 195, 198 &
Sinus rhythm, normal axis and no additional
listed abnormality. \\
PTB & S0318, S0331, S0381, S0387, S0391,
S0393, S0394 &
Sole diagnostic code 426783006. \\
CPSC2018 & A0039, A0118, A0132, A0172, A0212,
A0223, A0239, A0555 &
Sole diagnostic code 270492004. \\
\bottomrule
\end{tabular}
\end{table}

For the QT analysis, we use recordings obtained
after active drug administration in
ECG-RDVQ~\cite{SI-Johannesen2014}.
The drugs, doses and recording times are given
in Table~\ref{SI-tab:exposure}.

\begin{table}[!h]
\centering
\small
\caption{\textbf{ECG-RDVQ recordings used for the QT analysis.}
Recording times are relative to drug administration.
Participants may contribute to more than one treatment.}
\label{SI-tab:exposure}
\begin{tabular}{@{}llrrl@{}}
\toprule
Treatment & Dose & Recordings & Participants &
Postdose time (h) \\
\midrule
Dofetilide & 500 $\mu$g & 15 & 11 & 1--8 \\
Quinidine  & 400 mg     & 5  & 5  & 2--24 \\
Verapamil  & 120 mg     & 1  & 1  & 3 \\
\bottomrule
\end{tabular}
\end{table}

The ECG recordings are available through
PhysioNet~\cite{SI-Goldberger2000}.
To detect beat centers, we apply a 5--25 Hz
bandpass filter, square the filtered signal and
smooth it using an 80-ms moving average.
Peaks are then detected using adaptive thresholds.
The sampling frequencies, window lengths and
smoothing settings for each dataset, including
MIT--BIH~\cite{SI-Moody2001}, are given in
Table~\ref{SI-tab:preprocessing}.

\begin{table}[!h]
\centering
\small
\caption{\textbf{ECG window extraction and smoothing.}
The pre- and post-center durations define the ECG
window around each beat center. The smoothing
window length is given in samples.}
\label{SI-tab:preprocessing}
\begin{tabular}{@{}lrrrr@{}}
\toprule
Dataset & Sampling (Hz) & Pre (ms) & Post (ms) &
Smoothing (samples) \\
\midrule
LUDB      & 500  & 350 & 450 & 21 \\
PTB       & 1000 & 300 & 400 & 43 \\
CPSC2018  & 500  & 350 & 350 & 21 \\
MIT--BIH  & 360  & 400 & 400 & 15 \\
ECG-RDVQ  & 1000 & 400 & 600 & 43 \\
\bottomrule
\end{tabular}
\end{table}

For independent evaluation, we exclude LUDB
recordings used during model development and
pilot analyses. In PTB-XL~\cite{SI-Wagner2020},
we select recordings with a NORM likelihood
of at least 80 and exclude those with
extra-beat or pacing flags.

\clearpage

\section{MorphECG parameter estimation}\label{SI-sec:si-fitting}

\begin{figure}[!h]
\centering
\includegraphics[width=\linewidth]{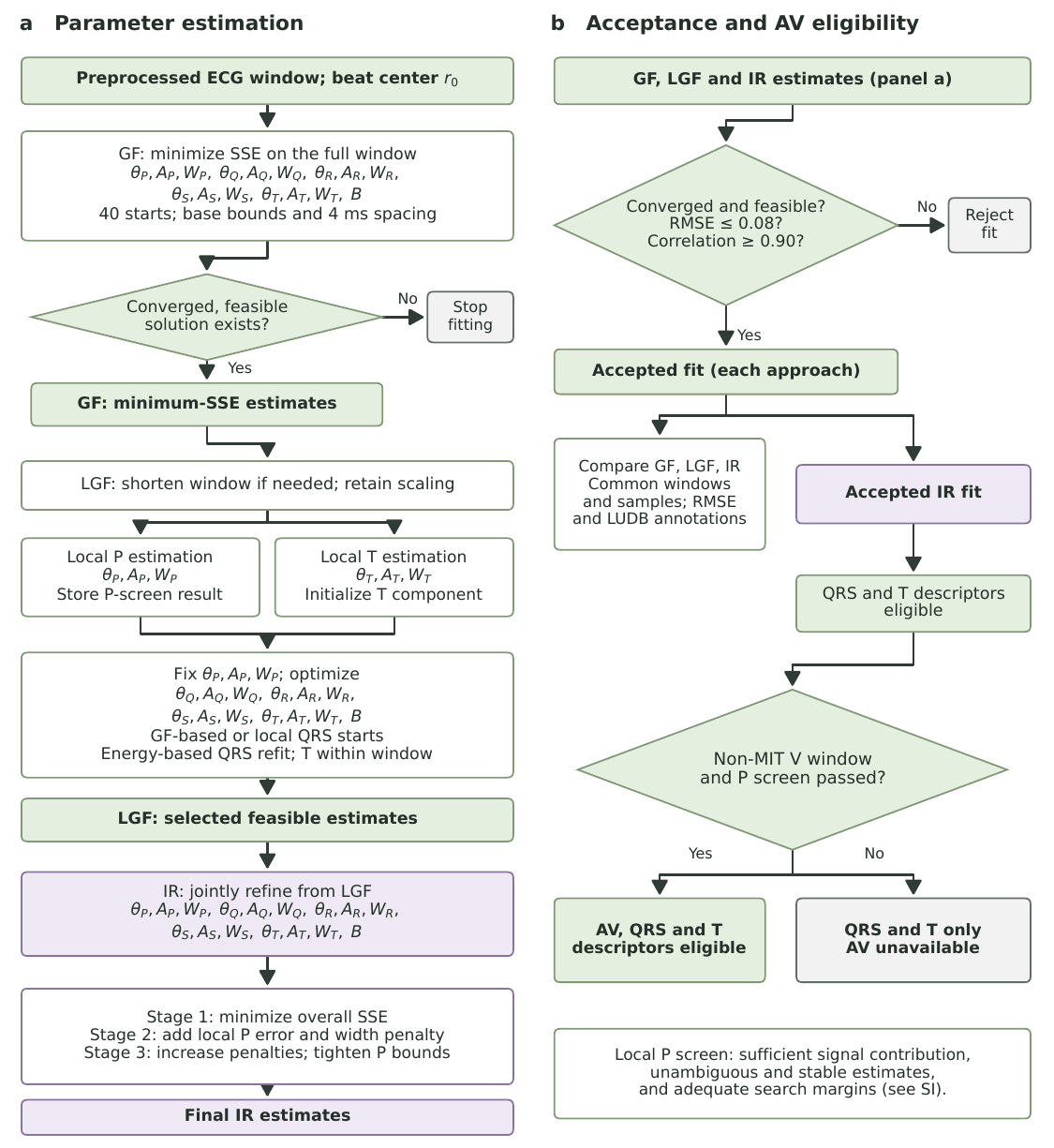}
\caption{\textbf{MorphECG parameter estimation and screening.}
(a) Parameter estimation using global fitting (GF),
local--global fitting (LGF) and iterative refinement (IR).
(b) Fit acceptance and eligibility for regional scoring.}
\label{SI-fig:estimation-workflow}
\end{figure}

Figure~\ref{SI-fig:estimation-workflow} summarizes the three
fitting approaches (GF, LGF and IR), the criteria used
to accept the fitted waveforms, and the additional
screening required for regional scoring.

The base parameter bounds are given in Table~2 of the
main text, where $L_P=\max(0.02,r_0-0.36)$ and
$U_T=\min(T_b-0.03,r_0+0.52)$, with time expressed in
seconds. Additional constraints used during local
estimation, LGF and IR are given in
Table~\ref{SI-tab:fitting-settings}. Local P and T amplitudes
and baseline coefficients are estimated by least squares,
selecting the largest reduction in SSE relative to the
baseline alone. The QRS support must accommodate the gate
delays (Section~\ref{SI-sec:si-paired} describes the energy interval).

\begin{table}[!h]
\centering
\small
\caption{\textbf{Parameter estimation settings.}
Width ranges, baseline models and temporal constraints
used during local estimation, LGF and IR.}
\label{SI-tab:fitting-settings}
\begin{tabular}{@{}lp{0.24\linewidth}p{0.56\linewidth}@{}}
\toprule
Stage & Parameter & Setting \\
\midrule
Local estimation
& P width & 50--220 ms \\
& T width & 50--380 ms \\
& P baseline & Quadratic \\
& T baseline & Linear \\
\midrule
LGF
& QRS support & 5--95\% energy interval extended by
35 ms on each side, covering at least $r_0\pm60$ ms
and bounded by $[0.005,T_b]$ s \\
& P end & At or before R location \\
& T component & Within fitted window; peak $\geq80$ ms after $r_0$ \\
\midrule
IR
& P width & 50--220 ms \\
& P end & At least 50 ms before $r_0$ \\
\bottomrule
\end{tabular}
\end{table}

During IR, the P component is refined in three stages.
The permitted changes in P width and peak location
are progressively restricted, while the penalty weights
are increased to limit deviations from the initial
local P estimate (Table~\ref{SI-tab:stages}).
Here, $E_{P,0}$ is the energy of the initial P component
within the local search interval, with a minimum
value of $10^{-6}$.

\begin{table}[!h]
\centering
\small
\caption{\textbf{Constraints and penalty weights used in IR.}
Permitted changes in P width and peak location are
relative to the initial local P estimate.
The penalty weights $\lambda$ and $\mu$ are defined
in Eq.~10 of the main text.}
\label{SI-tab:stages}
\begin{tabular}{@{}lrrrr@{}}
\toprule
Stage & Width change (ms) & Peak change (ms)
& $\lambda$ & $\mu/E_{P,0}$ \\
\midrule
1 & $\pm30$ & $\pm15$ & 0 & 0 \\
2 & $\pm30$ & $\pm10$ & 2 & 0.05 \\
3 & $\pm15$ & $\pm8$  & 4 & 0.10 \\
\bottomrule
\end{tabular}
\end{table}

Since an accepted ECG fit does not necessarily provide
a reliable P estimate, we apply additional screening
before AV scoring. The screening criteria assess the
contribution of the P component to the fit, the presence
of competing peaks, and the stability of the estimated
peak and width. These criteria are developed using
the primary LUDB recordings and are given in
Table~\ref{SI-tab:p-screen}.

\begin{table}[!h]
\centering
\small
\caption{\textbf{P-component screening for AV scoring.}
The P estimate must satisfy these criteria to be
eligible for AV scoring.}
\label{SI-tab:p-screen}
\begin{tabular}{@{}p{0.30\linewidth}p{0.66\linewidth}@{}}
\toprule
Criterion & Requirement \\
\midrule
Signal contribution
& Reduction in baseline SSE $\geq50\%$;
ratio of absolute P amplitude to residual RMS $\geq4$ \\

Peak ambiguity
& Competing peaks more than 40 ms from the selected
peak give at most 90\% of the best SSE reduction \\

P width
& $55<W_P<215$ ms \\

Distance from search limits
& More than 5 ms from the left and extended right
($r_0-0.050$ s) search limits \\

Peak stability
& Peak differences $\leq25$ ms between linear and
quadratic baselines and $\leq15$ ms between original and
extended searches \\

Width stability
& Width differs by at most 30 ms \\
\bottomrule
\end{tabular}
\end{table}

To compare reconstruction accuracy across GF, LGF
and IR, we calculate reconstruction errors using
common samples from windows accepted by all three
approaches. For comparison with the primary LUDB
annotations, we use the last annotated P wave
between successive R peaks. The P screen does not
establish P--QRS association.

\clearpage

\section{Regional scoring and evaluation}
\label{SI-sec:si-measurements}\label{SI-sec:si-paired}\label{SI-sec:independent}

The reference values and variability of the descriptors
are estimated from ten recordings for AV scoring and
eleven for QRS and T scoring. To avoid division by very
small variability estimates, we use minimum values of
$10^{-3}$ ms for timing and width descriptors and
$10^{-6}$ for amplitude ratios.

To examine whether model-derived QRS descriptors offer
an advantage over direct waveform measurements, we also
calculate QRS energy width. For this, we calculate the
squared differences between adjacent smoothed and retained
ECG samples whose midpoints lie within 150 ms of $r_0$.
The width extends from the left sample at 5\% cumulative
energy to the right sample at 95\%. We compare the ability
of the different measures to distinguish MIT N from
MIT V using AUROC, with MIT V as the positive class.

{
For each region, we recalibrate the reference medians and
variability scales after excluding one eligible Ref recording
at a time and using LUDB, PTB and PTB-XL separately as
references. The fitted descriptors, eligibility and evaluation
groups remain unchanged.
} For the QT analysis, we calculate QTcF using
Fridericia's correction~\cite{SI-Fridericia2003} from the
median QT and RR values of each recording before
aggregation by participant.

For independent evaluation, we use 500-Hz lead-II ECGs
from LUDB and PTB-XL. Each window extends 350 ms before
and 450 ms after the detected beat center, and the ECG
is smoothed using a 21-sample window. GF uses one
waveform-informed and 39 sampled starting vectors
within the parameter bounds.

To compare the estimated wave features with LUDB
annotations, we match each detected beat center to an
annotated QRS fiducial within 100 ms, without reusing
annotations. The preceding nonoverlapping P wave and
following nonoverlapping T wave are used for comparison.
Only waves fully contained within the fitted window
are evaluated. The fitting approaches are compared
using common samples. Note that the annotated QRS
fiducial may not coincide with the R peak.

%%%%%%%%%%%%%%%%%%%
\section{Reconstruction and component estimates}\label{SI-sec:atlas}

Of the 507 primary ECG windows, 499, 484 and 488 are
accepted by GF, LGF and IR, respectively. For the 478
windows accepted by all three approaches, the median
RMSE values are 0.0178, 0.0225 and 0.0217, respectively.
Across all accepted IR fits, the median RMSE and
correlation are 0.022 and 0.985, respectively.

Although GF gives the lowest median reconstruction
error, LGF and IR reduce the differences from the
primary LUDB annotations for P peak and width.
The R-peak discrepancy is unchanged, whereas the
T-peak discrepancy is larger
(Table~\ref{SI-tab:peaks}).

\begin{table}[!h]
\centering
\small
\caption{\textbf{Agreement with primary LUDB annotations.}
Median absolute differences (ms) between estimated and
annotated features for 31 P waves, 35 R peaks and
31 T peaks.}
\label{SI-tab:peaks}
\begin{tabular}{@{}lrrr@{}}
\toprule
Feature & GF & LGF & IR \\
\midrule
P peak  & 8.0  & 2.0 & 2.0 \\
R peak  & 2.0  & 2.0 & 2.0 \\
T peak  & 2.0  & 6.0 & 6.0 \\
P width & 50.4 & 6.0 & 6.2 \\
\bottomrule
\end{tabular}
\end{table}

We also compare different constraints on the P
component (Table~\ref{SI-tab:refinement}). Iterative
refinement gives a P-width discrepancy close to
that obtained by fixing the local P estimate, with
fewer estimates near the bounds than the loose and
tightly bounded joint fits.

\begin{table}[!h]
\centering
\small
\caption{\textbf{Effect of P-width constraints.}
Median absolute differences between nominal P width and
annotated duration for 31 P waves. Estimates near bounds
have widths within 0.2 ms of a parameter bound. Fixed initial P accepts
484 windows, whereas the remaining approaches
accept 488 each.}
\label{SI-tab:refinement}
\begin{tabular}{@{}lrr@{}}
\toprule
Method & Width difference (ms) & Estimates near bounds \\
\midrule
Fixed initial P            & 6.0  & -- \\
Fixed P width              & 6.0  & -- \\
Loose joint fit            & 13.2 & 223 \\
Tight hard bounds          & 8.0  & 433 \\
Iterative soft constraints & 6.2  & 31 \\
\bottomrule
\end{tabular}
\end{table}

GF gives a lower median RMSE in independent LUDB,
whereas the three approaches give similar errors in
PTB-XL (Table~\ref{SI-tab:external-fits}). Comparison with the
independent LUDB annotations shows that LGF and IR
reduce the differences in P peak, P width, QRS onset,
offset and span relative to GF
(Table~\ref{SI-tab:external-annotations}). However, the
discrepancy in T width increases.

\begin{table}[!h]
\centering
\small
\caption{\textbf{ECG reconstruction in independent LUDB
and PTB-XL.} Median RMSE and correlation ($r$) are
calculated on common samples from windows accepted
by all three approaches (164 LUDB and 184 PTB-XL).}
\label{SI-tab:external-fits}
\begin{tabular}{@{}llrrr@{}}
\toprule
Dataset (windows) & Method & Accepted & RMSE & $r$ \\
\midrule
LUDB (191) & GF  & 170 & 0.021 & 0.986 \\
           & LGF & 164 & 0.025 & 0.981 \\
           & IR  & 164 & 0.025 & 0.982 \\
\midrule
PTB-XL (190) & GF  & 189 & 0.019 & 0.990 \\
             & LGF & 184 & 0.020 & 0.988 \\
             & IR  & 185 & 0.019 & 0.989 \\
\bottomrule
\end{tabular}
\end{table}

\begin{table}[!h]
\centering
\small
\setlength{\tabcolsep}{2.5pt}
\caption{\textbf{Agreement with independent LUDB annotations.}
Median absolute differences [interquartile range] in ms.
Eligible windows have evaluable annotations; common
windows are those accepted by all three approaches.
Comparisons use common retained samples. The numbers of
contributing recordings are given in
parentheses.}
\label{SI-tab:external-annotations}
\begin{tabular}{@{}lrrrrr@{}}
\toprule
Feature & Eligible & Common & GF & LGF & IR \\
\midrule
P peak & 121 & 120 (16)
& 4.0 [2.0, 22.0]
& 2.0 [2.0, 4.0]
& 2.0 [2.0, 4.0] \\
P width vs. duration & &
& 16.1 [7.8, 52.0]
& 10.0 [6.0, 16.0]
& 8.7 [5.1, 15.4] \\
\midrule
QRS fiducial & 165 & 147 (18)
& 2.0 [0.0, 2.0]
& 2.0 [2.0, 2.0]
& 2.0 [2.0, 2.0] \\
QRS onset & &
& 30.8 [10.1, 55.3]
& 10.0 [6.0, 16.0]
& 10.0 [6.0, 16.0] \\
QRS offset & &
& 77.0 [11.1, 126.6]
& 8.0 [3.8, 14.5]
& 8.1 [3.8, 15.0] \\
QRS span vs. duration & &
& 97.4 [55.0, 169.4]
& 16.8 [9.0, 26.5]
& 16.3 [8.8, 25.6] \\
\midrule
T peak & 149 & 137 (18)
& 4.0 [2.0, 16.0]
& 6.0 [2.0, 12.0]
& 6.0 [2.0, 12.0] \\
T width vs. duration & &
& 75.0 [39.7, 114.5]
& 126.1 [95.1, 156.3]
& 125.6 [95.0, 156.0] \\
\bottomrule
\end{tabular}
\end{table}

In independent LUDB, two recordings have no accepted
IR windows, and
\heldSelectedMatchedHundredms{}/\heldLUWindows{}
detected beat centers match annotated QRS fiducials
within 100 ms. The median signed difference between
IR T width and annotated T duration is
+\heldTwidthIRSigned{} ms.

Smoothing alters sharp QRS features: across the primary
windows, 42-ms smoothing reduces the median QRS amplitude
range from 1.000 to 0.861 and increases the energy width
from 39 to 43 ms.

\begin{figure}[!h]
\centering
\includegraphics[width=\linewidth]{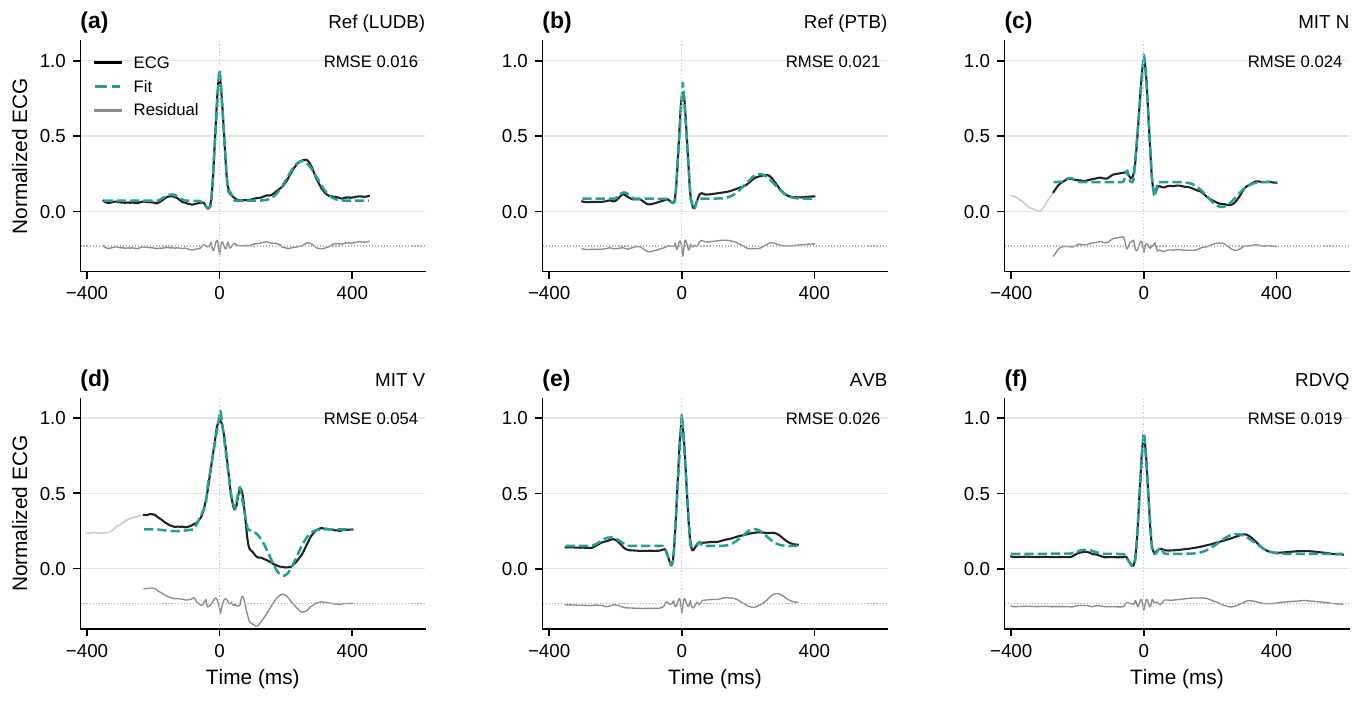}
\caption{\textbf{Representative ECG reconstructions using IR.} (a) Ref (LUDB), (b) Ref
(PTB), (c) MIT N, (d) MIT V, (e) AVB and (f) RDVQ. Each panel shows the normalized
ECG, reconstructed waveform, and RMSE; gray traces below the fits show shifted
residuals.}
\label{SI-fig:ir-reconstruction}
\end{figure}

\begin{figure}[!h]
\centering
\includegraphics[width=\linewidth]{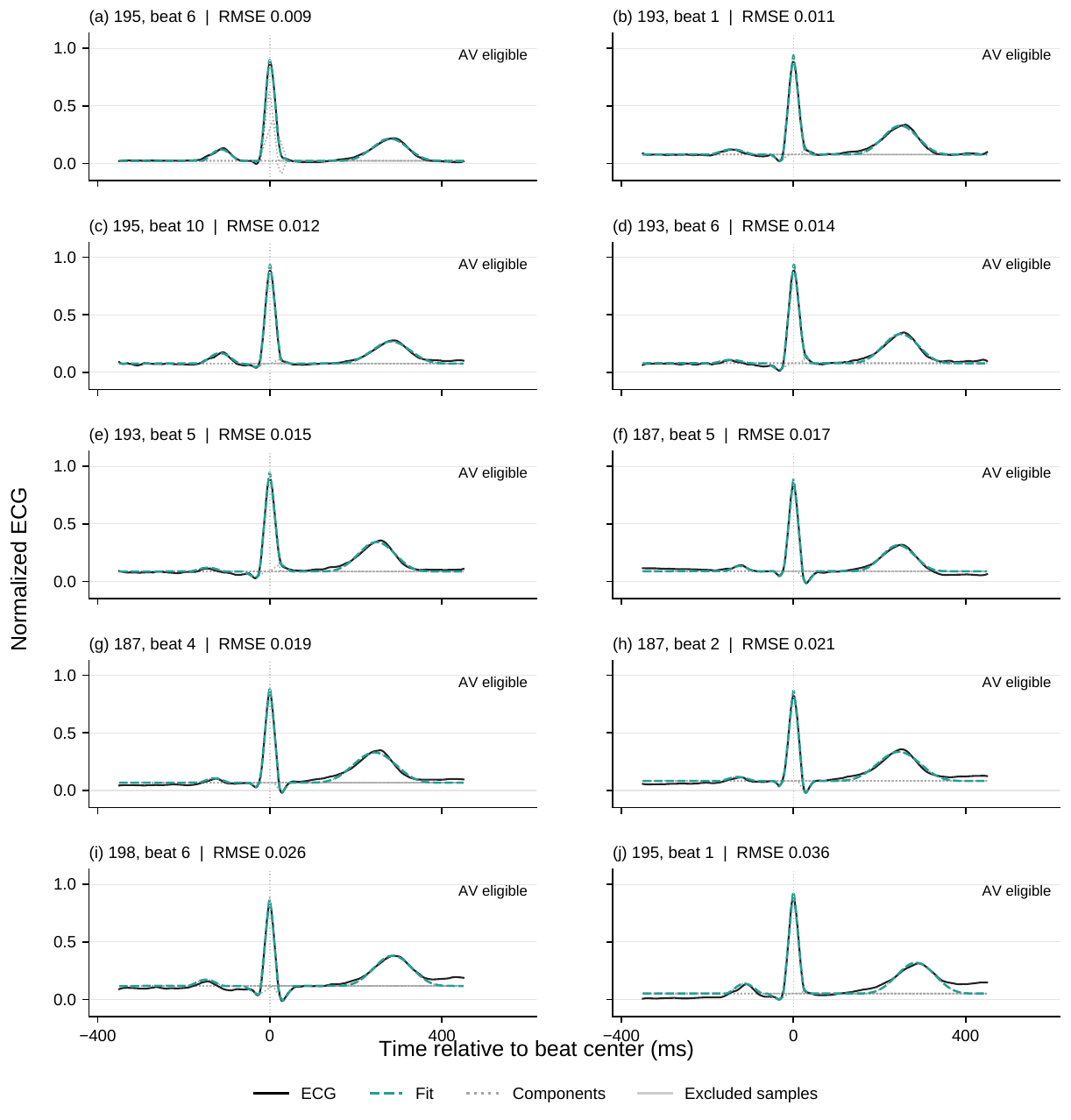}
\caption{\textbf{IR reconstructions in Ref (LUDB).} Ten ECG windows spanning the accepted
RMSE range, ordered by increasing RMSE. Each panel shows the ECG, fitted waveform
and individual components; gray traces indicate excluded samples.}\label{SI-fig:atlas-ludb}
\end{figure}

\begin{figure}[!h]
\centering
\includegraphics[width=\linewidth]{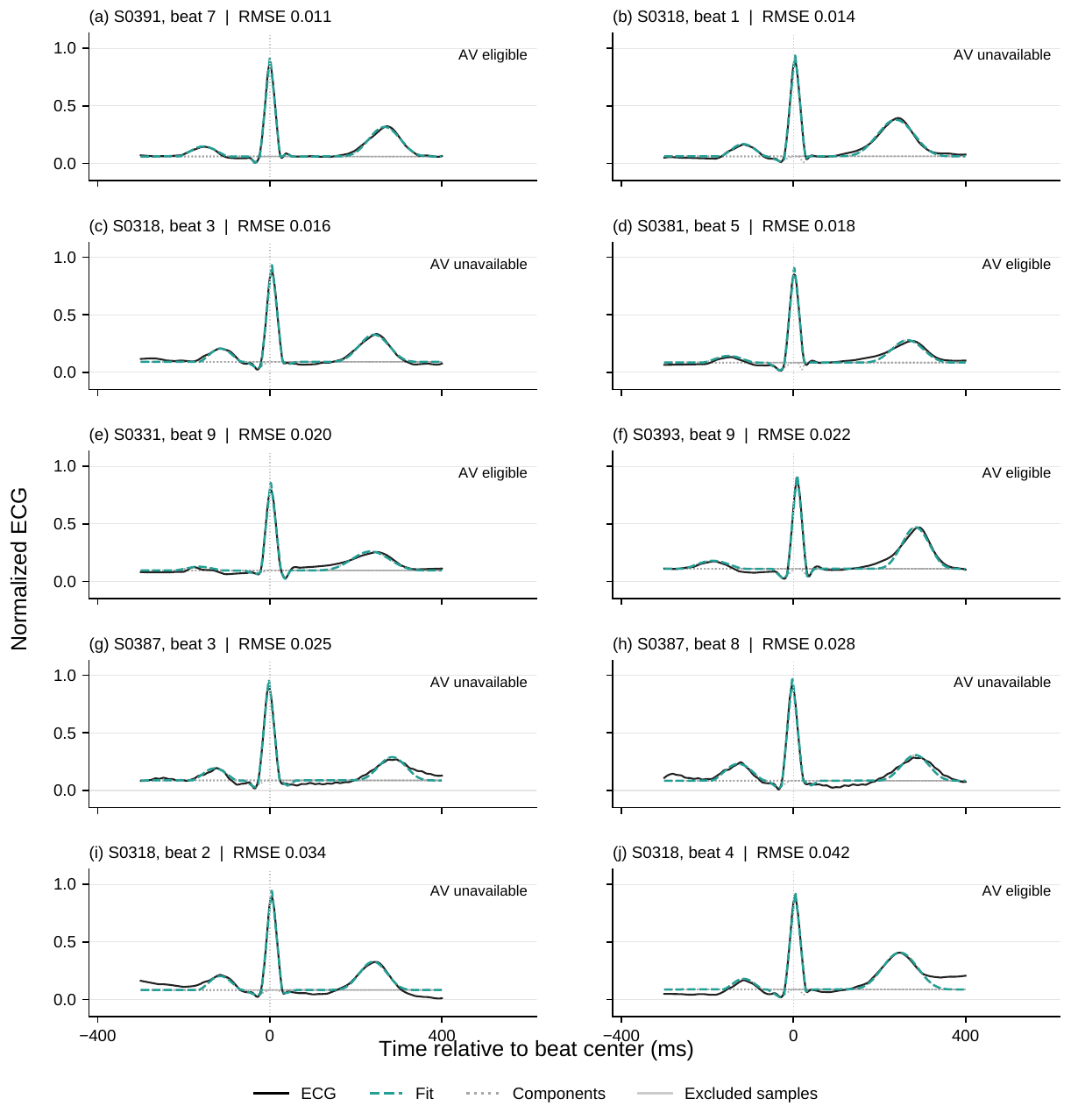}
\caption{\textbf{IR reconstructions in Ref (PTB).} Ten ECG windows spanning the accepted
RMSE range, ordered by increasing RMSE. Each panel shows the ECG, fitted waveform
and individual components; gray traces indicate excluded samples.}\label{SI-fig:atlas-ptb}
\end{figure}

\begin{figure}[!h]
\centering
\includegraphics[width=\linewidth]{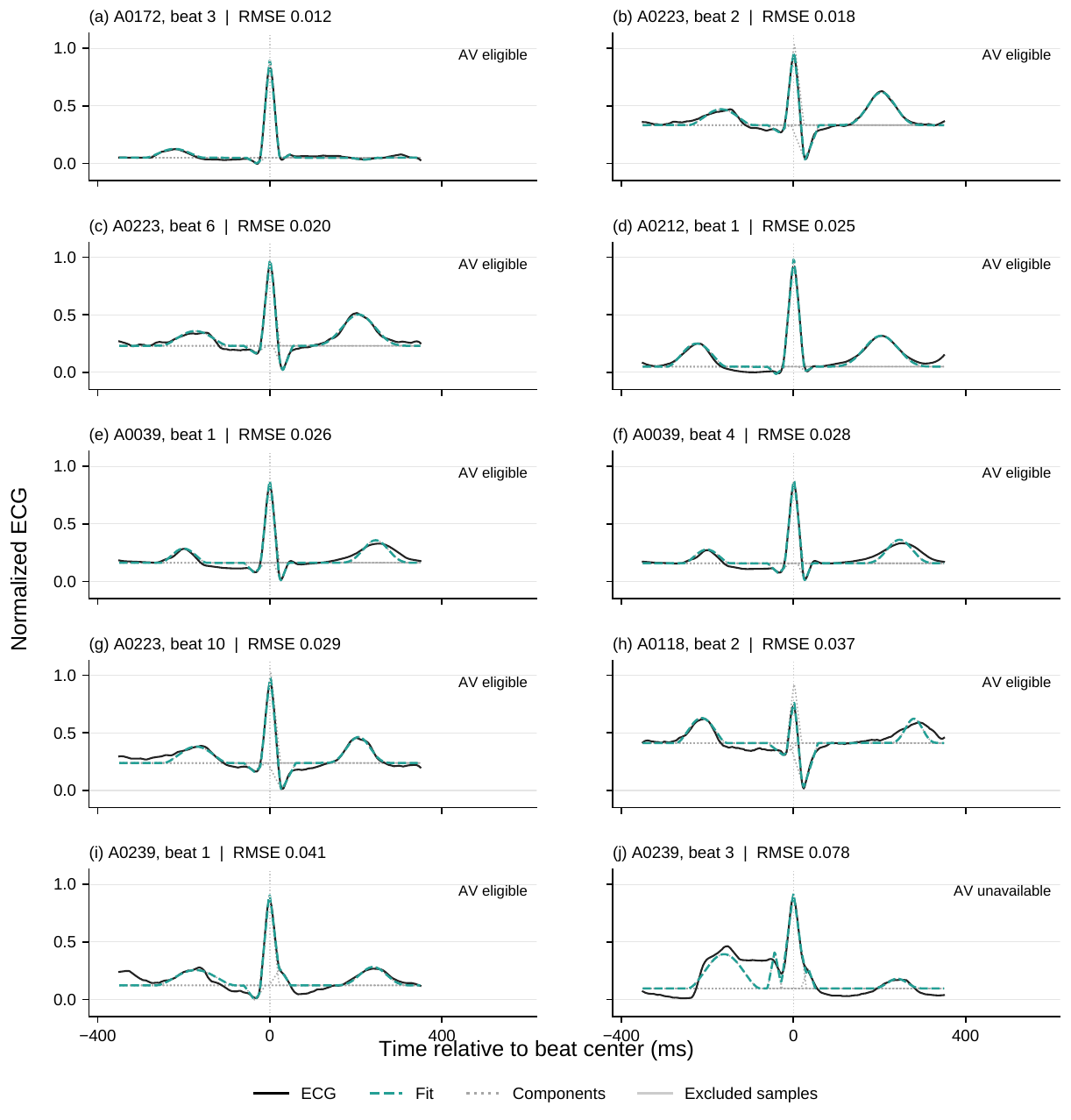}
\caption{\textbf{IR reconstructions in AVB (CPSC2018).} Ten ECG windows spanning the
accepted RMSE range, ordered by increasing RMSE. Each panel shows the ECG, fitted
waveform and individual components; gray traces indicate excluded samples.}\label{SI-fig:atlas-cpsc}
\end{figure}

\begin{figure}[!h]
\centering
\includegraphics[width=\linewidth]{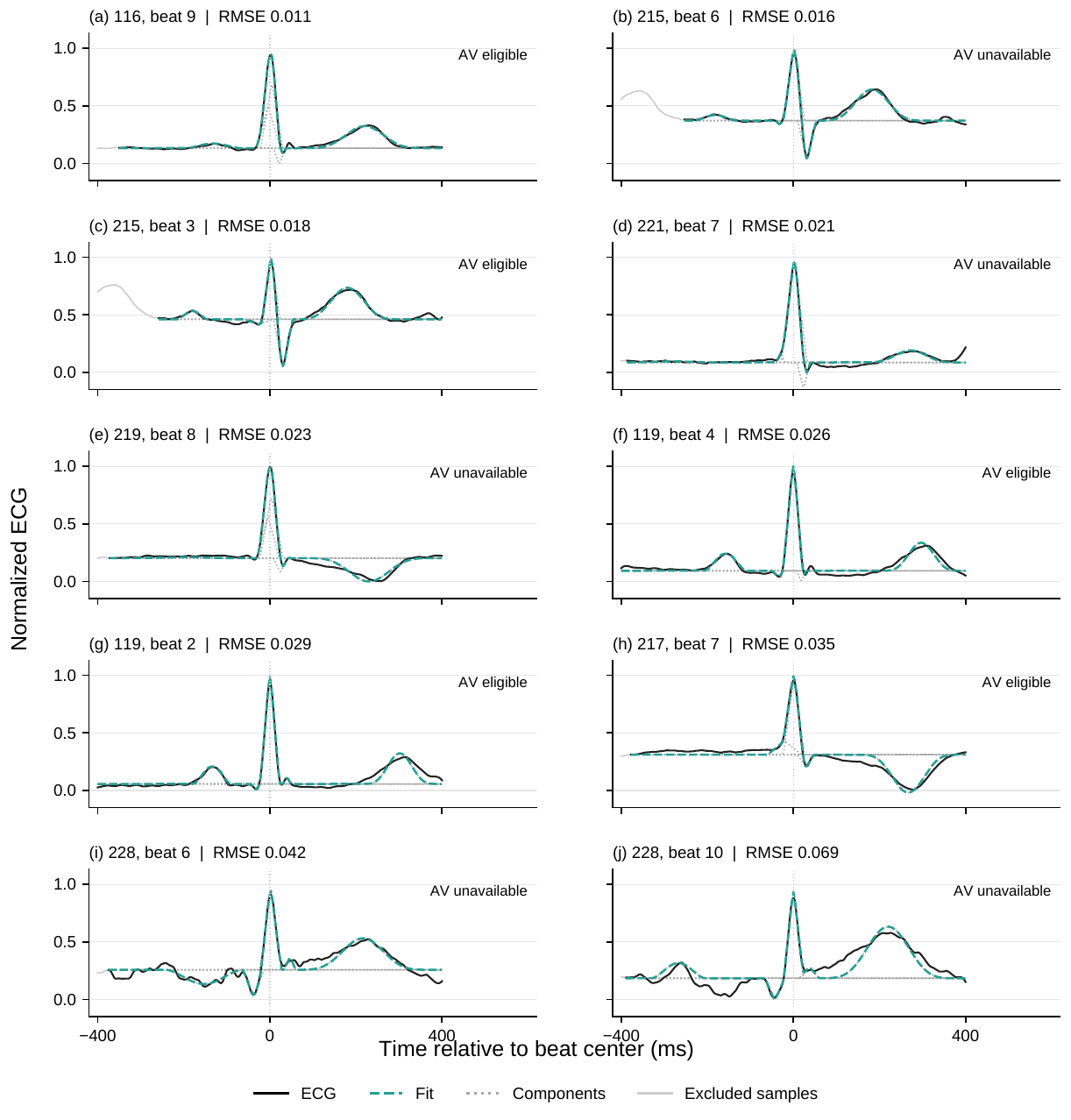}
\caption{\textbf{IR reconstructions in MIT N.} Ten ECG windows spanning the accepted RMSE
range, ordered by increasing RMSE. Each panel shows the ECG, fitted waveform and
individual components; gray traces indicate excluded samples.}\label{SI-fig:atlas-mit_n}
\end{figure}

\begin{figure}[!h]
\centering
\includegraphics[width=\linewidth]{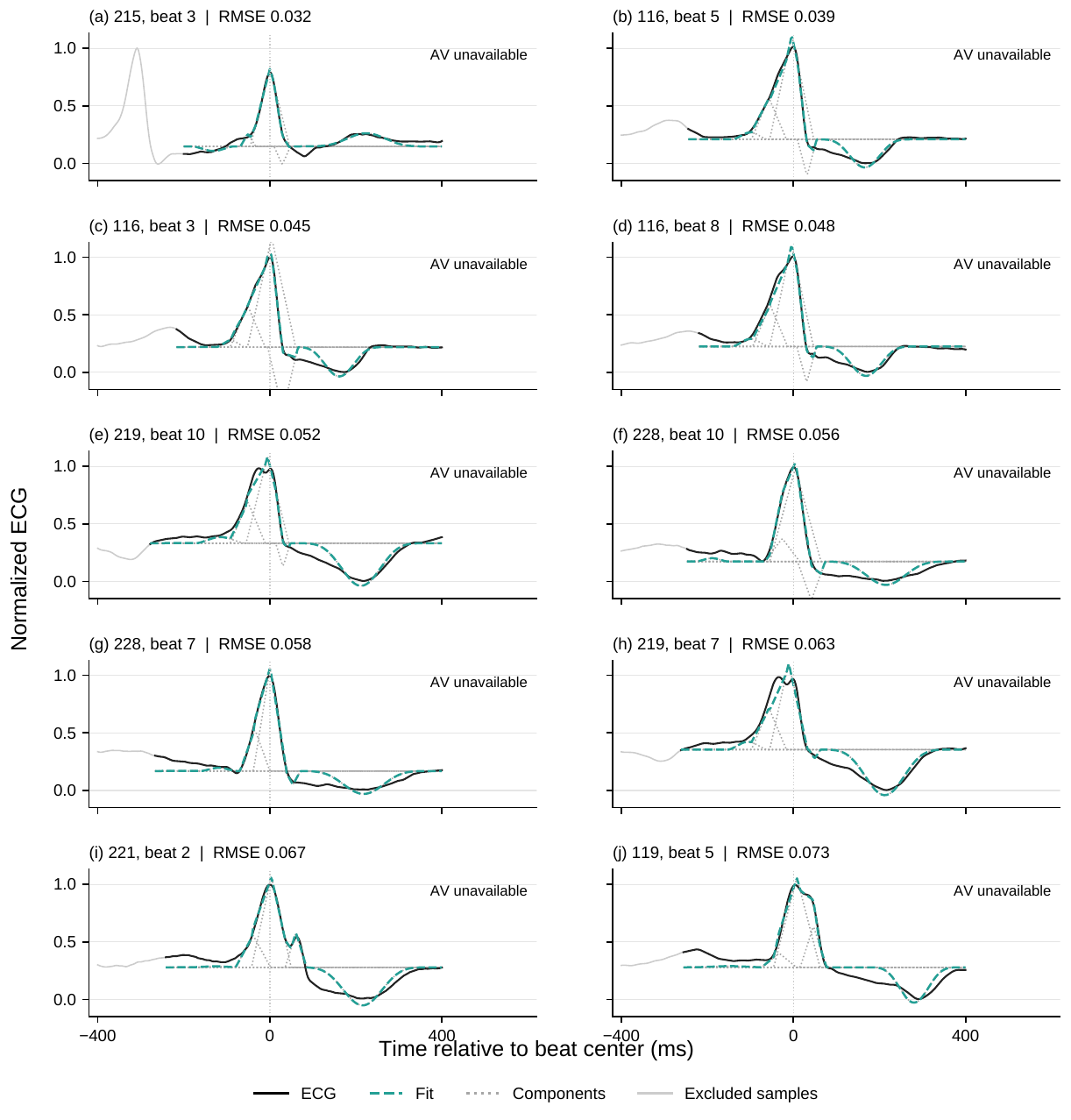}
\caption{\textbf{IR reconstructions in MIT V.} Ten ECG windows spanning the accepted RMSE
range, ordered by increasing RMSE. Each panel shows the ECG, fitted waveform and
individual components; gray traces indicate excluded samples.}\label{SI-fig:atlas-mit_v}
\end{figure}

\begin{figure}[!h]
\centering
\includegraphics[width=\linewidth]{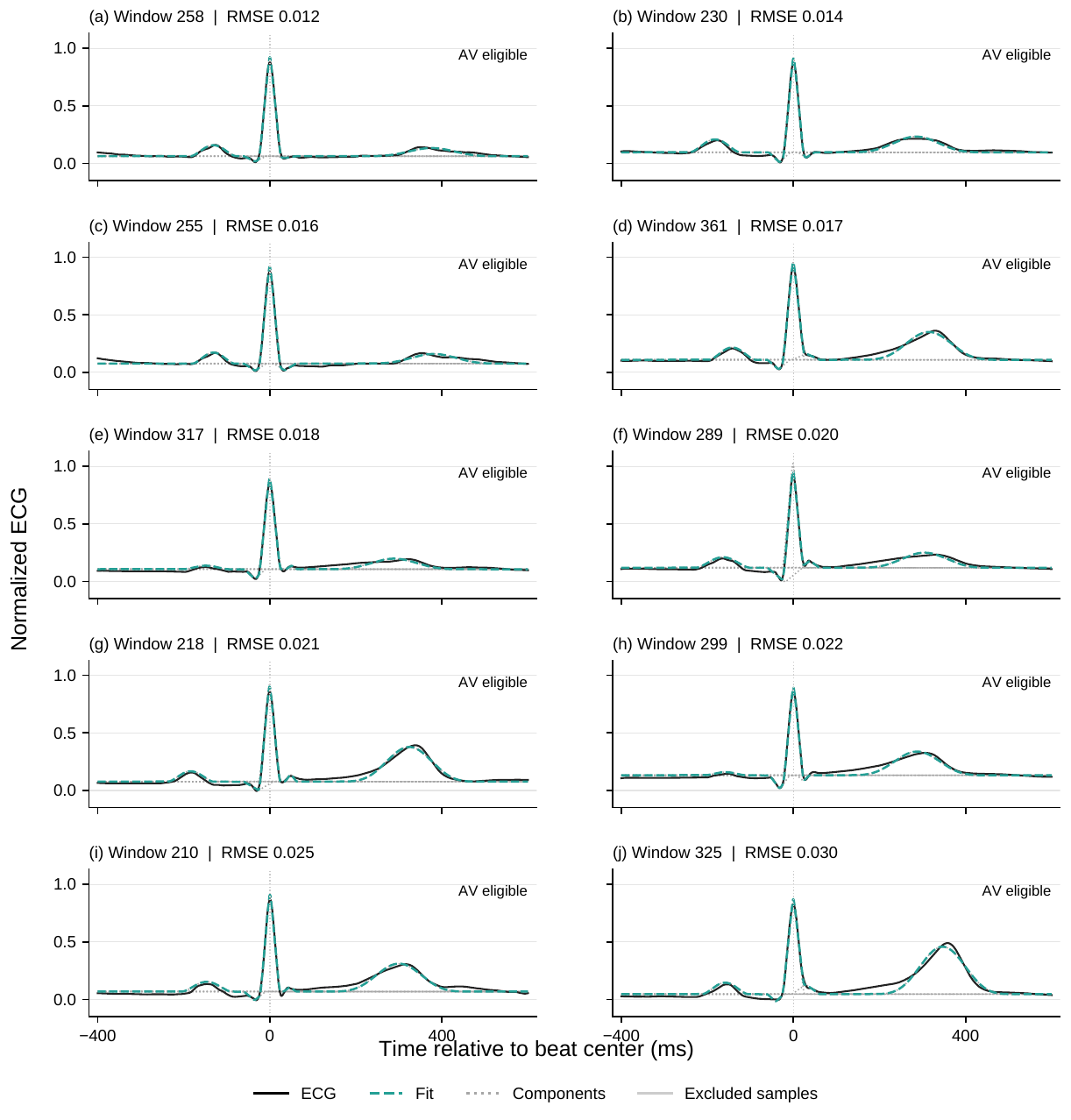}
\caption{\textbf{IR reconstructions in RDVQ (ECG-RDVQ).} Ten ECG windows spanning the
accepted RMSE range, ordered by increasing RMSE. Each panel shows the ECG, fitted
waveform and individual components; gray traces indicate excluded samples.}\label{SI-fig:atlas-rdvq}
\end{figure}

Figure~\ref{SI-fig:ir-reconstruction} shows representative
IR fits and residuals, whereas
Figs.~\ref{SI-fig:atlas-ludb}--\ref{SI-fig:atlas-rdvq}
show fits spanning the accepted RMSE range in each group.
Gray traces in the latter figures indicate samples excluded
from fitting.

\FloatBarrier
\section{Regional morphology results}
\label{SI-sec:regional-results}

The reference medians and variability scales used
to calculate the regional morphology scores are
given in Table~\ref{SI-tab:calibration}. Depending on
the descriptor, the score accounts for either an
increase or a deviation in either direction from
the reference median.

\begin{table}[!h]
\centering
\small
\caption{\textbf{Reference calibration of regional
morphology scores.}
Reference medians and robust variability scales are
estimated from 10 recordings for AV and 11 for QRS
and T. The prescribed direction specifies which
deviations contribute to the score. Timing and width
descriptors are in ms; amplitude ratios are dimensionless.}
\label{SI-tab:calibration}
\begin{tabular}{@{}lllrr@{}}
\toprule
Region & Descriptor & Direction & Median & Scale \\
\midrule
AV & P--R peak gap & Increase & 149.5 & 28.2 \\
   & P width & Either & 114.0 & 20.9 \\
\midrule
QRS & QRS span & Increase & 100.6 & 11.1 \\
    & R width & Increase & 45.8 & 2.76 \\
    & Q/R amplitude ratio & Either & -0.069 & 0.022 \\
    & S/R amplitude ratio & Either & -0.074 & 0.025 \\
\midrule
T & R--T peak gap & Increase & 266.0 & 26.7 \\
  & T width & Increase & 299.7 & 45.5 \\
  & T/R amplitude ratio & Either & 0.300 & 0.082 \\
\bottomrule
\end{tabular}
\end{table}

\begin{figure}[!h]
\centering
\includegraphics[width=\linewidth]{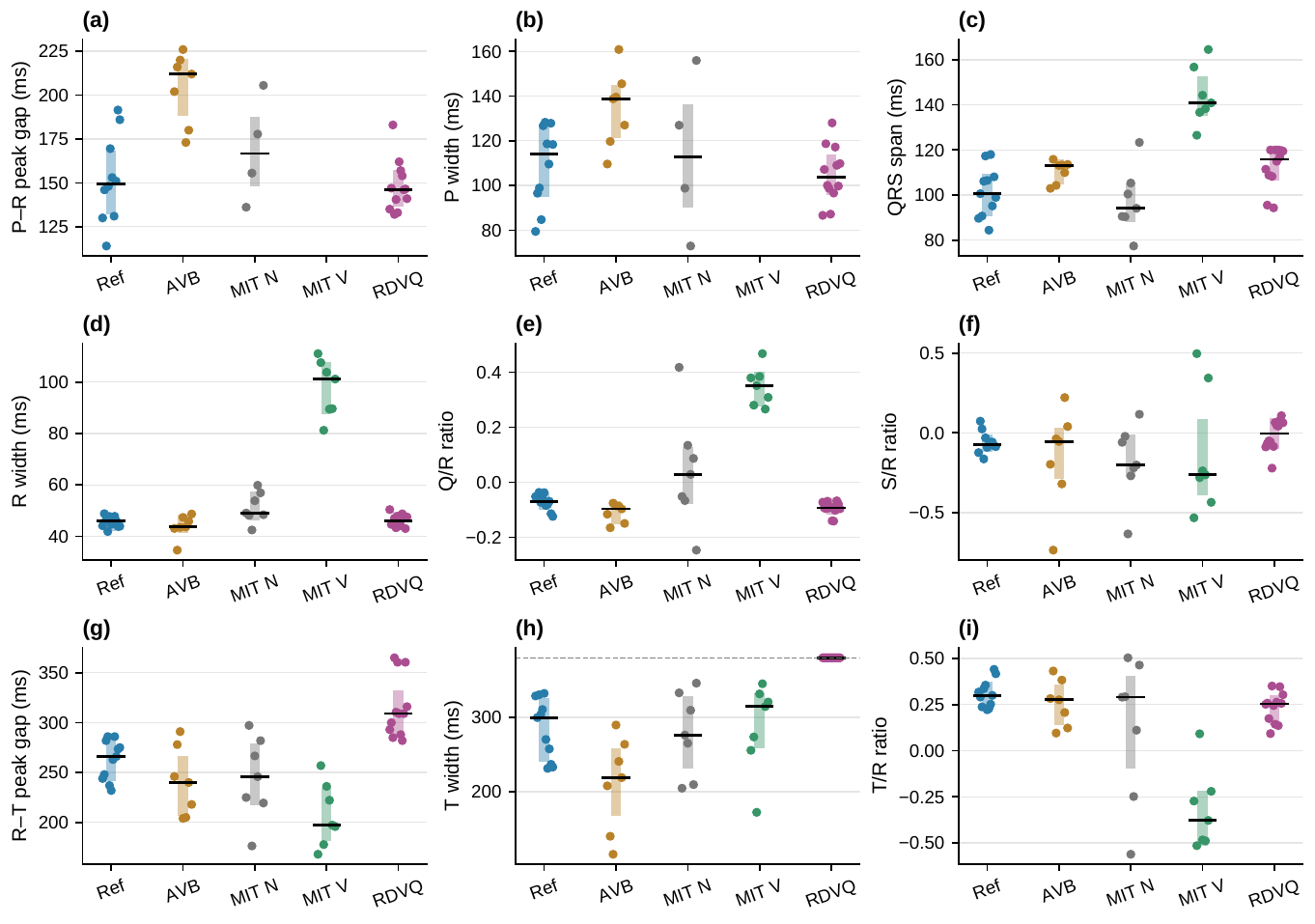}
\caption{\textbf{Model-derived descriptors across
the primary ECG groups.}
(a,b) AV descriptors, (c--f) QRS descriptors and
(g--i) T descriptors. Points represent eligible summaries.
Black marks and bars indicate medians and
interquartile ranges, respectively.
The upper bound on $W_T$ is shown in (h).}
\label{SI-fig:descriptors}
\end{figure}

Figure~\ref{SI-fig:descriptors} shows the distribution
of the nine model-derived descriptors across the
ECG groups. To examine their relative contributions
to the regional scores, we calculate the fraction
of the squared score attributable to individual
descriptors or groups of descriptors. The higher
AV scores in AVB are mainly associated with a
larger P--R peak gap, with a smaller contribution
from P width. In MIT V, both QRS widths and
amplitude ratios contribute to the higher QRS
scores. Among summaries with nonzero QRS scores,
amplitude ratios account for a median of 56.7\%
of the squared QRS score in MIT V, compared
with 88.1--98.1\% in the other groups. The T/R
amplitude-ratio deviation reaches the clipping
limit in six of the seven MIT V recordings.

To examine the dependence of regional scores on
individual Ref recordings, we exclude one recording
at a time, recalculate the reference medians and
variability scales, and obtain the regional scores
for all ECG groups (Table~\ref{SI-tab:reference-deletion}).
Although the ordering of AV scores in AVB and MIT N
changes in two of the ten comparisons, MIT V retains
the highest median QRS and T scores in all comparisons. We then examine the effect of the reference dataset
by using LUDB, PTB and PTB-XL separately as Ref
(Table~\ref{SI-tab:reference-source}). Although the
regional scores vary across reference cohorts,
MIT V consistently has the highest median QRS score.
However, the ordering of AV scores in AVB and MIT N
reverses when PTB is used as Ref, while the median
T scores of MIT N and MIT V become similar when
LUDB is used as Ref. Thus, the observed differences
in AV and T scores are more sensitive to reference
selection than those in QRS scores.

\begin{table}[!ht]
\centering\scriptsize\renewcommand{\arraystretch}{1.0}
\caption{{Median regional scores after excluding one eligible Ref recording at a time. The evaluation groups remain fixed, including the omitted recording in Ref. NA: unavailable.}}
\label{SI-tab:reference-deletion}
\begin{tabular}{@{}llrrrrrr@{}}
\toprule
Region & Excluded recording & Ref & AVB & MIT N & MIT V & RDVQ & PTB-XL \\
\midrule
AV & None & 0.626 & 1.681 & 1.047 & NA & 0.498 & 0.471 \\
 & 187 & 0.939 & 1.677 & 1.670 & NA & 0.872 & 0.789 \\
 & 193 & 0.905 & 1.552 & 1.639 & NA & 0.841 & 0.789 \\
 & 195 & 0.939 & 1.677 & 1.670 & NA & 0.872 & 0.789 \\
 & 198 & 0.905 & 1.552 & 1.639 & NA & 0.841 & 0.789 \\
 & S0331 & 0.784 & 1.943 & 1.107 & NA & 0.378 & 0.548 \\
 & S0381 & 0.772 & 1.839 & 1.095 & NA & 0.378 & 0.530 \\
 & S0387 & 0.598 & 1.645 & 0.856 & NA & 0.287 & 0.408 \\
 & S0391 & 0.970 & 1.803 & 1.639 & NA & 0.886 & 0.758 \\
 & S0393 & 0.784 & 1.943 & 1.107 & NA & 0.378 & 0.548 \\
 & S0394 & 0.614 & 1.860 & 0.900 & NA & 0.287 & 0.478 \\
\midrule
QRS & None & 1.067 & 2.609 & 3.710 & 4.697 & 2.604 & 2.534 \\
 & 187 & 1.015 & 2.587 & 3.714 & 4.754 & 2.185 & 2.241 \\
 & 193 & 0.953 & 2.549 & 3.710 & 4.535 & 2.508 & 2.520 \\
 & 195 & 1.164 & 2.587 & 3.764 & 4.754 & 2.569 & 2.546 \\
 & 198 & 0.933 & 2.386 & 3.680 & 4.614 & 2.123 & 2.158 \\
 & S0318 & 1.112 & 2.594 & 3.788 & 4.709 & 2.564 & 2.547 \\
 & S0331 & 0.968 & 2.557 & 3.512 & 4.560 & 1.872 & 2.020 \\
 & S0381 & 1.034 & 2.538 & 3.508 & 4.606 & 1.886 & 2.093 \\
 & S0387 & 1.093 & 2.408 & 3.470 & 4.494 & 1.767 & 2.024 \\
 & S0391 & 0.904 & 2.301 & 3.384 & 4.422 & 1.696 & 1.873 \\
 & S0393 & 0.933 & 2.459 & 3.427 & 4.569 & 1.827 & 1.933 \\
 & S0394 & 0.716 & 2.410 & 3.339 & 4.421 & 1.713 & 1.836 \\
\midrule
T & None & 0.506 & 0.650 & 1.367 & 2.893 & 1.467 & 0.956 \\
 & 187 & 0.528 & 0.582 & 1.292 & 2.904 & 1.535 & 0.969 \\
 & 193 & 0.499 & 0.618 & 1.185 & 2.898 & 1.409 & 0.830 \\
 & 195 & 0.607 & 0.766 & 1.470 & 2.905 & 1.509 & 1.016 \\
 & 198 & 0.570 & 0.582 & 1.280 & 2.898 & 1.395 & 0.849 \\
 & S0318 & 0.555 & 0.678 & 1.454 & 2.898 & 1.483 & 0.880 \\
 & S0331 & 0.607 & 0.766 & 1.470 & 2.905 & 1.597 & 1.016 \\
 & S0381 & 0.578 & 0.766 & 1.470 & 2.892 & 1.504 & 1.009 \\
 & S0387 & 0.532 & 0.671 & 1.288 & 2.892 & 1.535 & 0.942 \\
 & S0391 & 0.497 & 0.635 & 1.297 & 2.892 & 1.446 & 0.920 \\
 & S0393 & 0.543 & 0.678 & 1.460 & 2.892 & 1.470 & 1.002 \\
 & S0394 & 0.543 & 0.678 & 1.460 & 2.892 & 1.470 & 1.002 \\
\bottomrule
\end{tabular}
\end{table}

\begin{table}[!ht]
\centering\small
\caption{{Median regional scores under four reference calibrations. Numbers in parentheses are calibration sample sizes. The evaluation groups remain fixed; scores for calibration members are in-sample. NA: unavailable.}}
\label{SI-tab:reference-source}
\begin{tabular}{@{}llrrrrrr@{}}
\toprule
Region & Calibration & Ref & AVB & MIT N & MIT V & RDVQ & PTB-XL \\
\midrule
AV & Combined (10) & 0.626 & 1.681 & 1.047 & NA & 0.498 & 0.471 \\
 & LUDB (4) & 1.668 & 4.178 & 2.435 & NA & 1.148 & 1.558 \\
 & PTB (6) & 1.144 & 2.273 & 2.972 & NA & 1.915 & 1.367 \\
 & PTB-XL (20) & 0.919 & 2.667 & 1.343 & NA & 0.484 & 0.649 \\
\midrule
QRS & Combined (11) & 1.067 & 2.609 & 3.710 & 4.697 & 2.604 & 2.534 \\
 & LUDB (4) & 0.930 & 1.862 & 2.990 & 4.468 & 1.570 & 1.856 \\
 & PTB (7) & 0.766 & 2.515 & 3.603 & 4.460 & 2.521 & 2.506 \\
 & PTB-XL (20) & 0.375 & 0.853 & 1.895 & 4.280 & 0.697 & 0.738 \\
\midrule
T & Combined (11) & 0.506 & 0.650 & 1.367 & 2.893 & 1.467 & 0.956 \\
 & LUDB (4) & 0.991 & 1.659 & 2.887 & 2.887 & 2.531 & 1.953 \\
 & PTB (7) & 0.896 & 0.527 & 1.352 & 3.003 & 2.732 & 1.602 \\
 & PTB-XL (20) & 0.697 & 0.670 & 1.654 & 2.887 & 2.377 & 0.809 \\
\bottomrule
\end{tabular}
\end{table}

We also compare the descriptors obtained from Ref
with those from the independent PTB-XL cohort
(Table~\ref{SI-tab:external-descriptors}).
All 20 PTB-XL recordings are eligible for scoring
in the three regions. Although the AV descriptors
are similar between the two cohorts, PTB-XL has
a larger median QRS span and T width, along with
greater variability in amplitude ratios.

\begin{table}[!h]
\centering
\small
\setlength{\tabcolsep}{3.5pt}
\caption{\textbf{Comparison of model-derived
descriptors between Ref and PTB-XL.}
Values are medians [interquartile ranges] of
recording-level descriptors.
The AV comparison includes \heldrefAVN{} Ref and
\heldptAVN{} PTB-XL recordings, while the QRS and
T comparisons include \heldrefQRSN{} and
\heldptQRSN{} recordings, respectively.}
\label{SI-tab:external-descriptors}
\begin{tabular}{@{}lrr@{}}
\toprule
Descriptor & Ref & PTB-XL \\
\midrule
P--R peak gap (ms)
& 149.5 [134.7, 165.4]
& 150.0 [139.8, 162.0] \\
P width (ms)
& 114.0 [97.1, 124.7]
& 110.5 [100.5, 122.2] \\
\midrule
QRS span (ms)
& 100.6 [92.9, 107.3]
& 115.0 [105.4, 118.5] \\
R width (ms)
& 45.8 [44.0, 47.0]
& 45.0 [42.5, 50.6] \\
Q/R ratio
& -0.069 [-0.082, -0.055]
& -0.079 [-0.118, -0.045] \\
S/R ratio
& -0.074 [-0.089, -0.045]
& -0.069 [-0.130, -0.006] \\
\midrule
R--T peak gap (ms)
& 266.0 [246.0, 278.5]
& 253.0 [245.5, 280.5] \\
T width (ms)
& 299.7 [247.2, 319.6]
& 330.8 [299.8, 375.7] \\
T/R ratio
& 0.300 [0.245, 0.346]
& 0.341 [0.240, 0.388] \\
\bottomrule
\end{tabular}
\end{table}

%The 11 Ref recordings may not represent distinct patients, and possible patient overlap between PTB and PTB-XL cannot be assessed.

\FloatBarrier
\section{Paired morphology and QT results}\label{SI-sec:paired-results}

\begin{figure}[!h]
\centering
\includegraphics[width=\linewidth]{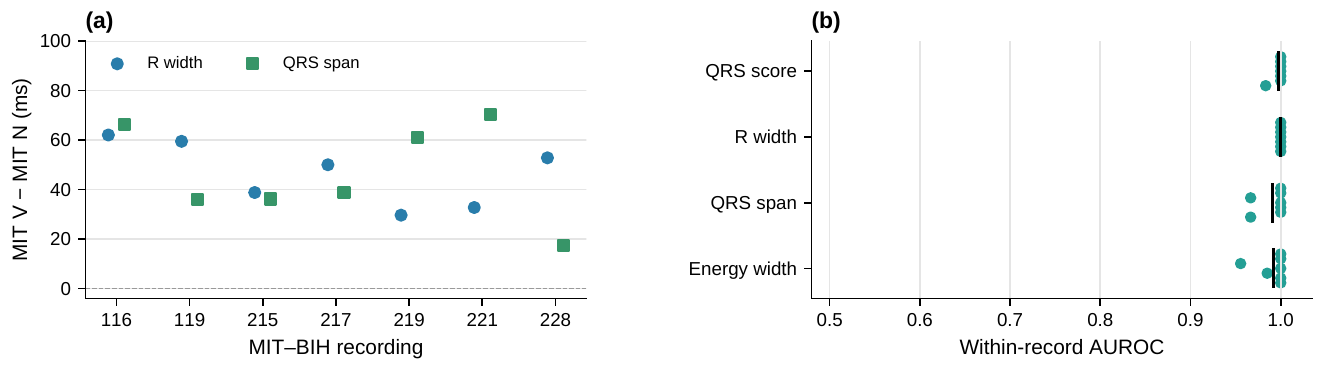}
\caption{\textbf{Comparison of QRS morphology between
MIT N and MIT V.}
(a) Differences in R width and QRS span between
ventricular and normal beats within each of the
seven paired recordings.
(b) Within-record AUROC for distinguishing MIT V
from MIT N using R width, QRS span, direct energy
width and the regional QRS score.
Black marks indicate the mean AUROC across recordings.}
\label{SI-fig:mit-width-auroc}
\end{figure}

Both R width and QRS span are higher in MIT V than
in MIT N in all seven paired recordings
(Fig.~\ref{SI-fig:mit-width-auroc}a). For distinguishing
MIT V from MIT N within recordings, the mean AUROCs
for R width, QRS span, direct energy width and the
QRS score are 1.000, 0.990, 0.992 and 0.998,
respectively (Fig.~\ref{SI-fig:mit-width-auroc}b).
Combining descriptors does not improve discrimination
over R width alone in this comparison.

\begin{figure}[!h]
\centering
\includegraphics[width=\linewidth]{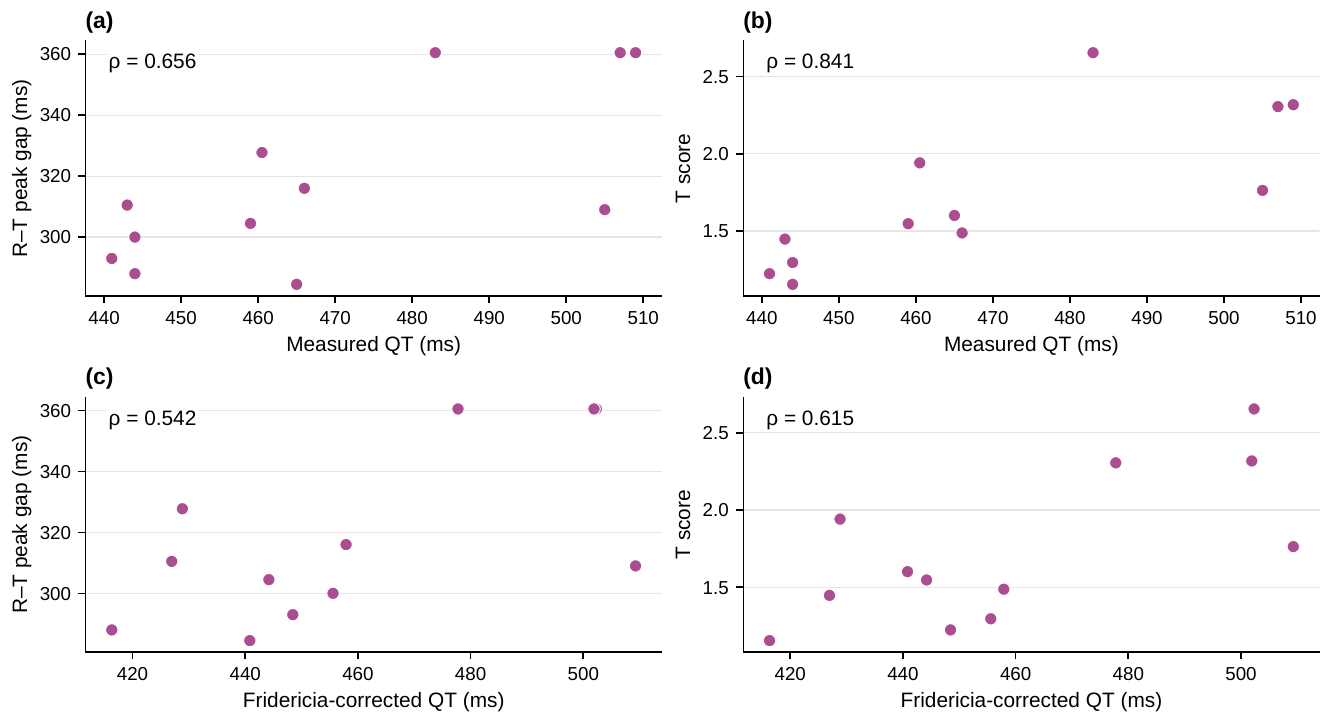}
\caption{\textbf{Association between T morphology
and QT.}
(a,b) R--T peak gap and regional T score versus
measured QT.
(c,d) Corresponding comparisons with
Fridericia-corrected QT (QTcF).
Each point represents one participant ($n=12$),
and $\rho$ denotes Spearman's rank correlation
coefficient.}
\label{SI-fig:qt}
\end{figure}

The associations of individual T descriptors and
the regional T score with QT and QTcF are shown in
Fig.~\ref{SI-fig:qt} and Table~\ref{SI-tab:qt}.
The T score has a higher absolute rank correlation
with QT than any individual descriptor, whereas for
QTcF its correlation is only slightly higher than
that of the T/R amplitude ratio. In RDVQ, the estimated T width lies within 3.3 ms of
its 380-ms upper bound in 178 of 179 windows.
Excluding $W_T$ from the T score leaves its
correlations with QT and QTcF unchanged at the
reported precision.

\begin{table}[!h]
\centering
\small
\caption{\textbf{Correlations of T descriptors and
regional T score with QT and QTcF.}
Spearman's rank correlation coefficients across
12 RDVQ participants. The T score is calculated
with and without the T-width descriptor ($W_T$)
to examine its contribution to the observed
correlations.}
\label{SI-tab:qt}
\begin{tabular}{@{}lrr@{}}
\toprule
Descriptor & QT & QTcF \\
\midrule
R--T peak gap       &  0.656 &  0.542 \\
T width             &  0.131 &  0.131 \\
T/R amplitude ratio & -0.424 & -0.601 \\
\midrule
T score                 & 0.841 & 0.615 \\
T score excluding $W_T$ & 0.841 & 0.615 \\
\bottomrule
\end{tabular}
\end{table}

Since the analysis uses active postdose recordings
without matched baseline or placebo recordings,
these associations do not establish drug-induced
changes in T morphology.

\FloatBarrier

\end{document}